# Neural Operator–Assisted Full Waveform Inversion With Auxiliary Consistency Constraints and Its Application

**Fansheng Xiong[1], Jiawei Liu[2*], and Jie Yan[3]**

[1] Beijing Institute of Mathematical Sciences and Applications, Beijing, China

[2] Advanced Institute for Materials Research, Tohoku University, Sendai, Japan

[3] Lincang Technician College, Lincang, Yunnan, China

*Corresponding author: Jiawei Liu (**jwliu1119@gmail.com**)

## Abstract

Full waveform inversion (FWI) provides high-resolution estimates of subsurface structures, while its performance remains strongly dependent on the initial model and the constraints provided by seismic observations. This study presents a neural operator–assisted FWI framework in which operator learning is integrated with physics-based iterative inversion through neural network reparameterization. A pretrained neural operator predicts an initial velocity model from seismic observations, which is subsequently refined by minimizing a composite objective function through differentiable forward modeling. To mitigate the ill-posedness of FWI under limited seismic data coverage, consistency constraints are formulated to incorporate complementary information from auxiliary data pair consist of velocity models and corresponding wavefields. Physical and structural constraints derived from these models are imposed via Helmholtz residual and model-space consistency losses, respectively. Numerical experiments with the Marmousi model demonstrate that neural-operator-predicted initial models improve velocity recovery relative to conventional smoothed initial models. With learned initial models, auxiliary consistency constraints further reduce the velocity model root-mean-square errors by 13.3% and 7.8% for single-source and four-source inversions, respectively. The framework is further applied to ambient noise tomography in southern California using a pretrained elastic Helmholtz neural operator and regional auxiliary model-space constraints. The resulting inversions exhibit less pronounced deep high-velocity anomalies while retaining major shallow basin structures and comparable waveform fits. These findings highlight the importance of incorporating complementary model information into waveform inversion, particularly when the available seismic observations provide insufficient constraints on subsurface velocity structures.

**Keywords:** full waveform inversion; neural operators; neural network reparameterization; auxiliary consistency constraints; seismic imaging; ambient noise tomography

# 1 Introduction

Imaging geological structures and physical property variations at high resolution is a central objective of geophysical exploration and studies of the Earth's interior. Seismic full waveform inversion (FWI) is an important tool for high-resolution subsurface imaging. Unlike conventional traveltime tomography, FWI minimizes the misfit between observed and simulated seismograms, exploiting traveltime, amplitude, and phase information to recover more detailed subsurface physical properties and their spatial distributions (Tarantola, 1984; Virieux & Operto, 2009). FWI has been widely applied to velocity model building and reservoir characterization in hydrocarbon exploration (Virieux & Operto, 2009; Warner et al., 2013), regional-scale imaging of crustal and lithospheric structures (Tape et al., 2010), and global-scale imaging of mantle structure (Fichtner, 2011; Bozdağ et al., 2016). However, FWI is a highly nonlinear and nonunique inverse problem whose outcome depends on the quality of the initial model, the frequency content of the observations, and the acquisition geometry. Moreover, repeated wave propagation simulations and gradient evaluations make large-scale FWI computationally demanding.

Conventional FWI is typically formulated as a nonlinear optimization problem and solved using gradient-based local optimization, with gradients of the objective function commonly evaluated through the adjoint-state method (Tromp et al., 2005; Plessix, 2006). Depending on the formulation of the wave equation and the representation of seismic data, FWI can be performed in the time or frequency domain. Time-domain FWI matches waveforms by simulating their temporal evolution, allowing broadband seismic records to be used simultaneously and different wave types to be selected through time windowing (Tarantola, 1984; Warner et al., 2013). However, repeated time stepping and the storage or recomputation of wavefields required for adjoint gradient evaluations incur substantial computational costs in large-scale three-dimensional (3-D) inversions. Frequency-domain FWI solves the wave equation at selected frequencies, allowing progressively higher frequencies to be introduced to recover velocity structures at different spatial scales (Pratt, 1999; Sirgue & Pratt, 2004). For acquisition systems with many sources, direct frequency-domain solvers can also exploit the fact that different sources at a given frequency share the same system matrix. Nevertheless, the large linear systems arising from frequency-domain wave equations remain computationally demanding in terms of both solution time and memory, particularly at high frequencies and for large 3-D elastic models (Virieux & Operto, 2009).

In addition to computational cost, the dependence of FWI on the initial velocity model remains a major obstacle to its practical application. When the initial model differs substantially from the true subsurface structure, traveltime discrepancies between predicted and observed seismograms may exceed half the dominant period, causing conventional waveform-misfit minimization to suffer from cycle skipping and converge to an erroneous local minimum. Traveltime tomography is commonly used to recover the low-wavenumber velocity structure and provide a background model for FWI (Zelt & Barton, 1998; Virieux & Operto, 2009). Reflection waveform inversion exploits velocity information along reflected-wave propagation paths to improve the recovery of deep background velocity structures (Xu et al., 2012; Zhou et al., 2015). Bunks et al. (1995) introduced a multiscale strategy that progressively incorporates higher-frequency data to recover velocity structures from low to high wavenumbers. Sirgue and Pratt (2004) further investigated frequency selection for frequency-domain inversion. Alternative formulations, including optimal transport misfit functions (Engquist & Froese, 2014; Métivier et al., 2016), extended-search-space methods (van Leeuwen & Herrmann, 2013), and adaptive waveform inversion (Warner & Guasch, 2016), have also been developed to improve the properties of the objective function and mitigate cycle skipping. Although these methods reduce the sensitivity of FWI to the initial model to varying degrees, constructing a reliable initial velocity model remains challenging when low-frequency data are unavailable, the acquisition aperture is limited, or only a small number of sources are available.

Recent advances in deep learning have opened new avenues for rapid subsurface velocity model building. Data-driven approaches learn a nonlinear mapping from seismic observations to velocity models using large training data sets of paired velocity models and seismograms (Araya-Polo et al., 2018; Yang & Ma, 2019; Wu & Lin, 2020; Zhang & Lin, 2020). Once trained, a neural network can predict a velocity model from target seismograms in a single forward pass, without the repeated wave-equation solutions and model updates required by conventional FWI. However, predictive performance depends strongly on the velocity structures and acquisition conditions represented in the training data. A trained network may struggle to recover subsurface structures when the target geology, velocity range, source characteristics, or acquisition geometry differs substantially from those encountered during training. Furthermore, a velocity model obtained solely through supervised learning does not necessarily explain the target observations adequately. Rather than treating the network prediction as the final inversion result, using it as a initial model for subsequent waveform-based refinement offers a way to combine the predictive efficiency of data-driven methods with the physical constraints of conventional FWI (Vantassel et al., 2022).

In contrast to purely data-driven approaches, physics-informed deep learning incorporates the governing physics of seismic wave propagation into network training or iterative inversion, reducing the reliance on large labeled data sets. Physics-informed neural networks (PINNs) solve for seismic wavefields and subsurface parameters by incorporating wave-equation residuals, initial conditions, and boundary conditions into the loss function (Raissi et al., 2019). Rasht-Behesht et al. (2022) applied PINNs to acoustic forward modeling and inversion, examining velocity reconstruction in heterogeneous media for different source types. Huang and Alkhalifah (2022) improved PINN performance for high-frequency wavefields through frequency upscaling and network expansion. Another class of methods retains the numerical wave propagation solver within a differentiable computational framework, using automatic differentiation to evaluate gradients of the waveform misfit with respect to model parameters (Sun et al., 2020). Neural networks can also reparameterize the subsurface velocity model, replacing direct optimization of individual grid-point velocities with optimization of network parameters (Wu & McMechan, 2019; He & Wang, 2021). Sun et al. (2023) further developed implicit FWI with deep neural representations, in which subsurface parameters are represented continuously by a neural network whose parameters are updated through differentiable forward modeling. These studies illustrate how neural networks can contribute not only to direct velocity prediction but also to wave-equation-based iterative inversion by modifying model parameterization and optimization.

The development of neural operators has further broadened the applications of deep learning to seismic forward modeling and inversion. Unlike neural networks that typically learn mappings between finite-dimensional data representations, neural operators are designed to learn mappings between function spaces. Representative architectures include deep operator networks (DeepONets), Fourier neural operators (FNOs), and wavelet neural operators (WNOs) (Lu et al., 2021; Li et al., 2021; Tripura & Chakraborty, 2023; Kovachki et al., 2023). In seismic forward modeling, neural operators can approximate wave-equation solution operators by learning mappings from medium properties and source conditions to seismic wavefields, thereby reducing the cost of repeated numerical simulations during inversion. Yang et al. (2021) applied FNO-based learning to two-dimensional (2-D) acoustic wave propagation and FWI, and subsequently used U-shaped neural operators to learn the solution operator of the 2-D elastic wave equation, enabling elastic wavefield prediction for varying velocity models and source conditions and FWI through automatic differentiation (Yang et al., 2023). Zou et al. (2024) developed a Helmholtz neural operator (HNO) for 3-D elastic wave propagation and inversion, extending neural-operator applications to 3-D frequency-domain elastic wave modeling.

In addition to accelerating forward modeling, neural operators can learn inverse mappings from seismic records and acquisition parameters to subsurface velocity models. Zhu et al. (2023) developed Fourier-DeepONet, combining DeepONet with Fourier operators and incorporating source parameters into the network input to improve the adaptability of data-driven velocity prediction to different source conditions. Li et al. (2026) further employed an FNO-based network for elastic waveform inversion to jointly predict P- and S-wave velocities. Neural operators can therefore contribute to FWI in two complementary ways: by approximating the solution operator of the wave equation to accelerate forward modeling, and by learning an inverse mapping from seismic observations to velocity models to provide rapid predictions for subsequent iterative inversion. However, even with a suitable initial model and reduced forward-modeling costs, limited seismic observations may still provide insufficient constraints on subsurface velocity structures.

To improve velocity reconstruction in poorly constrained regions, model regularization and prior geophysical information have been incorporated into FWI to restrict the admissible range of model variations. Conventional regularization commonly exploits model smoothness, spatial gradients, or existing reference models. Asnaashari et al. (2013) introduced smoothness regularization and prior-model constraints into the FWI objective function, allowing existing velocity models to influence the iterative inversion beyond initialization. With advances in deep learning, generative models have also been used to extract geological structural information from existing models and impose constraints during inversion. For example, Mosser et al. (2020) trained generative adversarial networks to learn structural features of geological models and performed waveform inversion in the latent space defined by the generative model. Wang et al. (2024) used diffusion models to learn prior velocity-model distributions and incorporated them into FWI of target seismic observations. These approaches provide different means of exploiting velocity information beyond the target data. However, existing velocity models can differ considerably in geological structure, background velocity, and spatial resolution, and inappropriate prior information may bias the inversion. It therefore remains important to investigate how auxiliary velocity models can be selected on the basis of target seismic observations and how their information can be incorporated into inversion in accordance with the physics of seismic wave propagation.

These challenges also arise in ambient noise seismic imaging. Ambient noise tomography (ANT) exploits cross-correlations of continuous ambient seismic noise recorded at pairs of stations to retrieve empirical Green's functions that contain information about interstation wave propagation, enabling the reconstruction of subsurface velocity structures (Wapenaar, 2004; Shapiro et al., 2005; Sabra et al., 2005). Unlike conventional ANT, which primarily exploits surface-wave dispersion, ambient noise FWI makes further use of waveform information contained in empirical Green's functions to obtain more detailed velocity structures (Sager et al., 2018, 2020). However, spatial variations in station coverage, ambient noise source distributions, and the usable frequency band lead to uneven observational constraints on subsurface structures, while repeated elastic wavefield simulations increase computational costs. Zou et al. (2025) used a pretrained HNO for elastic forward modeling and applied it to ambient noise FWI in the northern Los Angeles basins of southern California. In the same region, Li et al. (2023) constructed a regional 3-D S-wave velocity model from ambient noise cross-correlations and surface-wave dispersion measurements, while Villa et al. (2023) obtained a 3-D basin depth model by combining seismic and gravity observations. These studies provide complementary information on regional velocity and geological structures. How such information from different geophysical investigations can be integrated into a new waveform inversion is a question of practical relevance.

In this study, we develop a full waveform inversion method that combines neural operators with auxiliary consistency constraints. To mitigate the dependence of FWI on the initial velocity model, we first construct an inverse network that accommodates a variable number of shot gathers and predicts a initial velocity model from target seismic observations, providing a warm start for subsequent iterative inversion. The subsurface velocity model is then represented by a neural network whose parameters are optimized through differentiable forward modeling and minimization of the target waveform misfit. To improve velocity reconstruction under limited seismic data coverage, we introduce auxiliary consistency constraints. Rather than directly penalizing deviations of the target velocity model from a single reference model, we select auxiliary samples based on the misfit between their simulated seismograms and target observations. Their physical and structural information is incorporated into the target inversion through shared network parameterization and consistency constraints based on the frequency-domain Helmholtz equation and model-space reconstruction. We further apply the auxiliary-model constraint concept to ambient noise full waveform inversion and explore the construction of auxiliary models from existing regional velocity models, previous inversion results, and geological structural information, with the aim of integrating findings from different geophysical investigations into subsequent inversions.

The remainder of this paper is organized as follows. Section 2 describes the neural operator–assisted FWI framework and the formulation of the auxiliary consistency constraints. Section 3 uses synthetic Marmousi experiments to investigate the effects of warm-start initialization, auxiliary consistency, and acquisition conditions on inversion performance. Section 4 applies the auxiliary-model constraint concept to ambient noise full waveform inversion along the SB1 profile in southern California. Section 5 discusses the integration of existing geophysical information and the limitations of the proposed approach. Section 6 summarizes the main conclusions.

# 2 Methods

To address the dependence of FWI on the initial model and the insufficient constraints on subsurface velocity structure provided by sparse seismic data, we develop an inversion framework combining neural operators, input-conditioned neural network reparameterization, and auxiliary consistency constraints.

We first use a initial velocity model as the conditioning input to a velocity-model network and iteratively invert the observed seismic data through differentiable forward modeling. A pretrained inverse network can be used to predict the initial model directly from seismic observations (Section 2.1). We then introduce independently constructed auxiliary velocity models and their precomputed wavefields, extending physical and model-space consistency constraints to additional network inputs and incorporating auxiliary information into the target inversion through shared network parameters (Section 2.2).

## 2.1 Neural Operator–Assisted Full Waveform Inversion

Let $m$ denote the subsurface model to be inverted and $F$ the forward modeling operator that maps $m$ to seismic observations. FWI estimates the subsurface velocity structure by minimizing the misfit between predicted and observed data:

$$\boldsymbol{m}^* = \underset{\boldsymbol{m}}{\operatorname{argmin}} \left[ \|\mathcal{F}(\boldsymbol{m}) - \boldsymbol{d}_{\text{obs}}\|_2^2 + \mathcal{R}(\boldsymbol{m}) \right], \tag{1}$$

where $\boldsymbol{d}_{\text{obs}}$ is observed seismic data, and $\mathcal{R}(\boldsymbol{m})$ is an optional regularization term.

Conventional grid-based FWI discretizes the subsurface velocity field on a spatial grid and updates individual grid-point velocities through iterative optimization. Although this parameterization offers considerable spatial flexibility, FWI remains a nonlinear and ill-posed inverse problem, particularly where subsurface structures are poorly constrained by limited source–receiver coverage (Virieux & Operto, 2009; Asnaashari et al., 2013; Lu & Wang, 2025). In addition to cycle skipping caused by inaccurate initial models, nonuniqueness associated with limited subsurface illumination may persist even with a suitable initial model and lead to high-frequency artifacts and spurious oscillations in poorly constrained regions (Virieux & Operto, 2009; Dong et al., 2019).

An alternative is to reparameterize the velocity model using a neural network, replacing optimization of independent grid-point velocities with optimization of network parameters. The network architecture constrains the representation and updates of the velocity field, introducing implicit regularization into FWI (Wu & McMechan, 2019; Wu & Ma, 2025). Building on this approach, we adopt an input-conditioned neural network parameterization and represent the subsurface velocity model as

$$\widehat{m} = f_\theta(m_0). \tag{2}$$

where $f_\theta$ is a neural network mapping with trainable parameters $\theta$, and $m_0$ is a initial model containing information about the subsurface velocity structure. Unlike neural network parameterizations that use random inputs, we condition the network on a initial velocity estimate and iteratively reconstruct the velocity model through differentiable forward modeling and waveform-misfit minimization. Figure 1 illustrates the inversion framework.

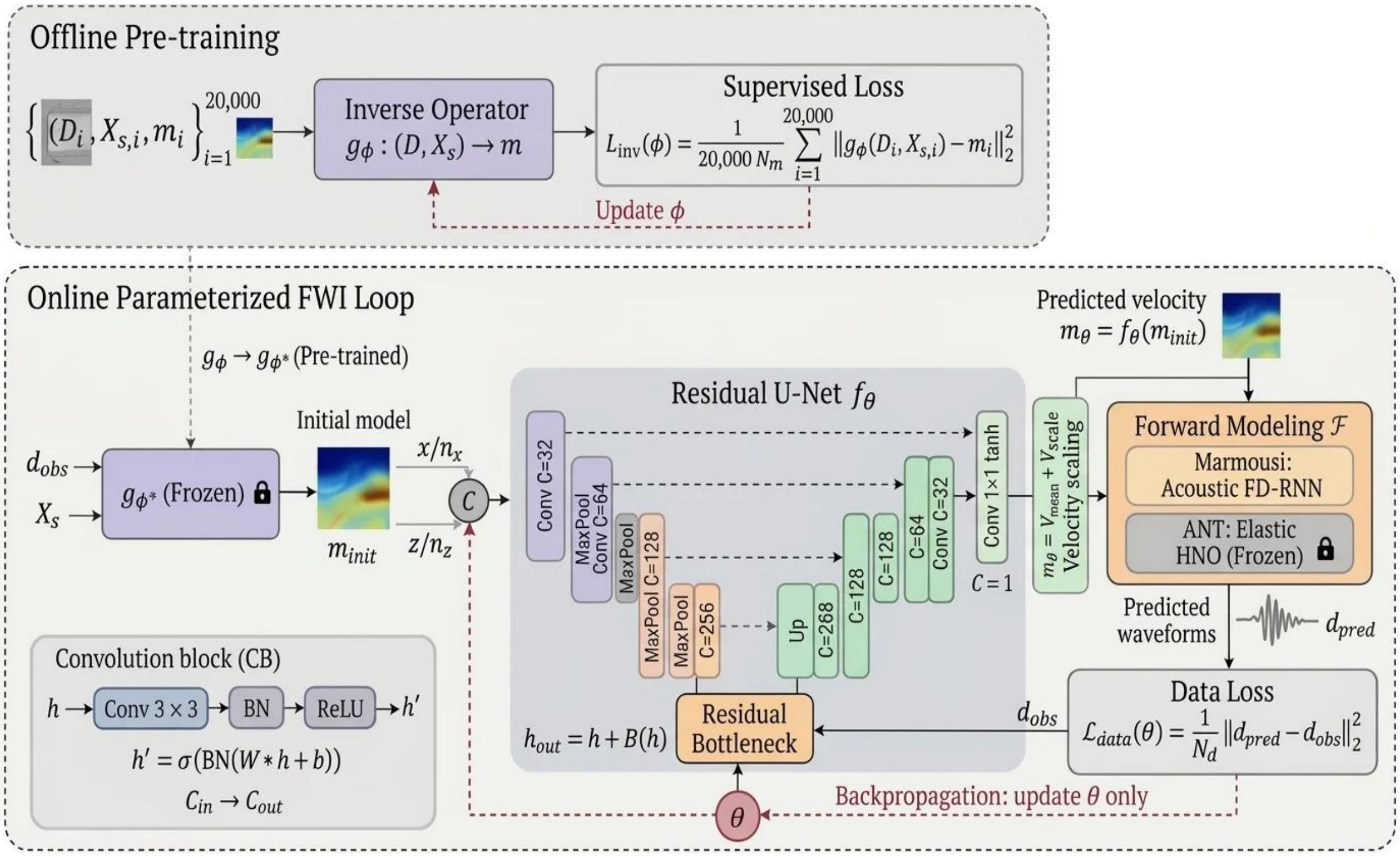

Figure 1. Schematic illustration of the neural operator-assisted FWI framework, consisting of offline inverse-network training and online parameterized inversion. The initial velocity model serves as the conditioning input to a residual U-Net, whose parameters are iteratively optimized through differentiable forward modeling and waveform-misfit minimization. The forward operator can be implemented using a numerical wave-equation solver or a pre-trained neural operator surrogate.

To obtain a initial velocity estimate containing meaningful structural information, we introduce a pretrained inverse network $g_\phi$ that learns the mapping from seismic observations to subsurface velocity models. As illustrated in the upper part of Figure 1, the inverse network takes normalized shot gathers $\widetilde{\mathcal{D}}_i$ and their corresponding source locations $X_{s,i}$ as inputs and is trained offline by minimizing the mean squared error between predicted and reference velocity models:

$$L_{\text{inv}}(\phi) = \frac{1}{N_{\text{tr}} N_m} \sum_{i=1}^{N_{\text{tr}}} \left\| g_\phi\left(\widetilde{D}_i, X_{s,i}\right) - \widetilde{m}_i \right\|_2^2. \tag{3}$$

where $N_{\text{tr}}$ is the number of training models, $N_m$ is the number of spatial grid points in each velocity model, and $m_i$ is the normalized reference velocity model. After training, the parameters $\phi^*$ of the inverse network are held fixed. Given the target observations, a single forward pass through the inverse network yields a initial velocity model $m_{\text{init}} = g_{\phi^*}(d_{\text{obs}}, X_s)$, which serves as the network input in Equation 2. We refer to this strategy of predicting a initial velocity model with a trained inverse network as warm-start initialization. When an existing regional velocity model is available, it can instead be supplied directly as the network input.

We use a residual U-Net as the velocity-model network $f_\theta$, as illustrated in the center of Figure 1. The initial velocity model is first concatenated with normalized spatial coordinates along the channel dimension. A multiscale encoder, a residual bottleneck, and a decoder with skip connections then extract and combine structural features at different scales. The encoder has 32, 64, 128, and 256 feature channels at successive levels. For the Marmousi experiments, the output layer uses a $1 \times 1$ convolution, a $tanh$ activation, and linear scaling to restrict predicted velocities to a prescribed range, namely $\boldsymbol{m}_\theta = V_{\text{mean}} + V_{\text{scale}} \tanh(\boldsymbol{a}_\theta)$, where $\boldsymbol{a}_\theta$ denotes the output of the final convolutional layer, and $V_{\text{mean}}$ and $V_{\text{scale}}$ determine the center and amplitude of the velocity range, respectively.

Convolutional weight sharing and the multiscale encoder–decoder architecture introduce spatial correlations into the velocity-field representation, providing implicit spatial regularization that can help suppress high-frequency artifacts (Wu & Lin, 2020; Rasht-Behesht et al., 2022). Furthermore, when the initial model is sufficiently correlated with the target velocity structure, the network can exploit existing information on the large-scale background velocity and local structural features, potentially facilitating velocity reconstruction. Unlike direct prediction by the inverse network, this parameterization allows biases in the starting estimate to be corrected by subsequent iterative inversion of the target observations.

During inversion, the velocity model predicted by the network, $m$, is passed to a differentiable forward operator to calculate synthetic seismic data for the specified source–receiver configuration:

$$d_{\text{pred}} = \mathcal{F}(\widehat{m}). \tag{4}$$

Depending on the application, the forward operator $F$ may represent different wave equations and numerical implementations. For the Marmousi experiments, we use a differentiable finite-difference solver formulated as a recurrent neural network (FD-RNN) to solve the 2-D scalar acoustic wave equation (Sun et al., 2023). For the ANT application, we employ a pretrained 2-D elastic Helmholtz neural operator (HNO) to predict frequency-domain seismic responses (Zou et al., 2025). Although the two implementations differ computationally, both allow gradients of the seismic response with respect to the input velocity model to be evaluated through automatic differentiation.

The optimization problem in Equation 1, originally formulated in terms of discrete velocity parameters, can thus be reformulated in terms of network parameters. For the squared waveform misfit used in the Marmousi experiments, we write

$$L_d(\theta) = \frac{1}{N_d} \left\| \mathcal{F}\left(f_\theta(m_0)\right) - d_{\mathrm{obs}} \right\|_2^2, \; \theta^* = \arg\min_{\theta} L_d(\theta). \tag{5}$$

where $N_d$ is the total number of data samples used in the misfit calculation. Because both the forward operator and the velocity-model network are differentiable, the waveform-misfit gradient in model space can be propagated to the network parameters through the chain rule:

$$\nabla_\theta L_d = \left(\frac{\partial \hat{m}}{\partial \theta}\right)^{\mathrm{T}} \nabla_{\hat{m}} L_d. \tag{6}$$

Throughout iterative inversion, only the parameters of the velocity-model network fθ are optimized; those of the pretrained inverse network and the forward neural-operator surrogate remain fixed. This procedure combines existing velocity information with physics-based inversion of the target observations, allowing the initial velocity estimate to be refined according to the actual seismic response.

Equation 2 defines a conditional mapping from an input velocity model to an output velocity model. Consequently, the same set of network parameters can be used to process input models with different spatial structures. In the following section, we exploit this property by introducing auxiliary input samples and their precomputed wavefields to extend the physical and model-space constraints on network optimization.

## 2.2 Auxiliary Consistency Constraints

In the preceding section, neural network reparameterization replaces direct optimization of the subsurface velocity model with optimization of network parameters. However, for sparse or uneven source–receiver coverage, the target waveform misfit alone may still be insufficient to constrain subsurface velocity structures (Górszczyk et al., 2021; Tan et al., 2024).

To make further use of the physical information contained in the wave equation, we draw on physics-informed deep learning and introduce auxiliary models with diverse velocity structures and their corresponding wavefields to establish physical consistency constraints. Because the target and auxiliary models are predicted by the same neural network, the structural information contained in the auxiliary samples can be incorporated into the target inversion through optimization of the shared network parameters.

Specifically, for the target inverse problem, the velocity-model network maps the initial velocity model $m_0$ to the predicted velocity model $m$. For the $k$th auxiliary reference model $m_{a,k}$, we first apply a spatial smoothing operator $S$ to construct the corresponding auxiliary input $m_{0,k}$. The same velocity-model network then generates an auxiliary velocity prediction $\widehat{m}_k$, such that

$$\widehat{m} = f_\theta(m_0), \quad m_{0,k} = S(m_{a,k}), \quad \widehat{m}_k = f_\theta(m_{0,k}), \qquad k = 1, \ldots, N_{\text{aux}}. \tag{7}$$

where $N_{\text{aux}}$ is the number of auxiliary models. As shown in Figure 2b, the target and auxiliary inputs share the same network parameters $\theta$. In the target branch, the predicted velocity model is constrained by the observed seismic data; in the auxiliary branch, physical and model-space consistency constraints are constructed from known auxiliary models and their corresponding wavefields. Rather than using the auxiliary models directly as reference models for the target velocity field, we constrain the network mapping under different input conditions. Information from the auxiliary samples is thus introduced into the optimization of shared network parameters and indirectly influences reconstruction of the target velocity model.

The effectiveness of auxiliary constraints depends on the structural diversity of the auxiliary models and their relevance to the target inverse problem. We therefore construct an auxiliary model library independently of the true target velocity structure, including procedurally generated models with horizontal and curved layers, faults, salt bodies, and intrusions, as well as patches extracted from the publicly available 2004 BP velocity benchmark (Billette & Brandsberg-Dahl, 2005). Neither the true target velocity model nor information derived from it is used to construct the auxiliary library, thereby avoiding leakage of target-model information into this library.

As illustrated in Figure 2a, we employ a two-stage auxiliary-model selection strategy to control the computational and storage costs of auxiliary wavefields and improve the relevance of auxiliary samples to the target inverse problem. First, a fixed subset of 600 candidate models is randomly sampled from the independent library of 3,498 velocity models without using the target observations. Synthetic seismograms are then calculated for the candidates under the same

source–receiver configuration as the target acquisition. The candidates are ranked according to the waveform misfit between their synthetic seismograms and the target observations:

$$s_k = \frac{1}{N_d} \left\| \mathcal{F}_{\text{num}}(m_{a,k}) - d_{\text{obs}} \right\|_2^2, \tag{8}$$

where $\mathcal{F}_{\text{num}}$ denotes a numerical wave-equation solver and $N_d$ is the number of data samples used in the waveform comparison. The candidates are ranked in ascending order of $s_k$, and the 300 lowest-misfit auxiliary models and their corresponding precomputed wavefields are retained. This selection strategy is intended to improve the compatibility of auxiliary samples with the current observational conditions and reduce the potential interference of substantially dissimilar auxiliary structures with optimization of the shared network. A small waveform misfit does not imply that an auxiliary model reproduces the true target velocity structure; rather, its seismic response is more compatible with the target data under the given acquisition conditions.

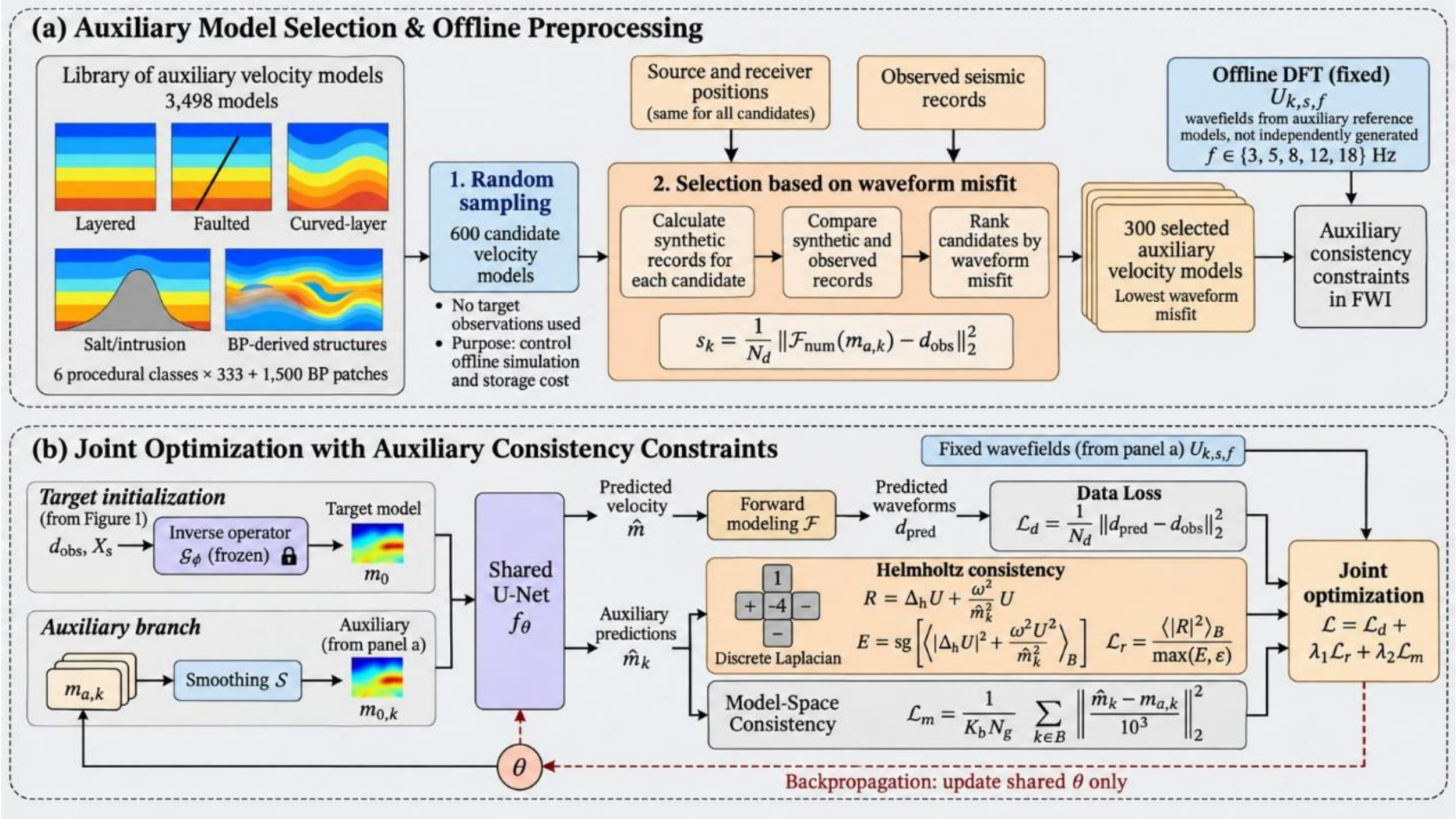

Figure 2. Schematic illustration of the proposed auxiliary consistency framework. (a) Auxiliary model selection and offline wavefield preprocessing. A fixed subset of 600 candidate models is randomly sampled from an independent library of 3,498 velocity models. The candidates are ranked according to their waveform misfit to the target observations under the same acquisition geometry, and the 300 lowest-misfit models and their corresponding precomputed frequency-domain wavefields are retained. (b) Joint optimization of the target and auxiliary branches through a shared residual U-Net. The target prediction is constrained by the waveform misfit, whereas the auxiliary predictions are constrained by the normalized Helmholtz residual and model-space reconstruction error. All three loss terms jointly update the shared

network parameters, while the auxiliary reference models and precomputed wavefields remain fixed throughout the inversion.

To avoid repeated wavefield solutions and backpropagation for multiple auxiliary predictions at each inversion iteration, we separate auxiliary wavefield computation from online network optimization. During preprocessing, a numerical forward solver computes time-domain wavefields for the auxiliary reference models. Complex wavefields at selected frequencies are extracted through a discrete Fourier transform during time stepping:

$$U_{k,s,f} = \Delta t \sum_{n=0}^{N_t-1} u_{k,s}^{n} \exp\left(-\mathrm{i}\omega_f n \Delta t\right), \tag{9}$$

where $k$, $s$, and $f$ index the auxiliary model, source, and frequency, respectively; $u_{k,s}^{n}$ denotes the wavefield at time step $n$; $\Delta t$ is the time-step size; $N_t$ is the number of time steps; and $\omega_f = 2\pi f$ is the corresponding angular frequency. Only the spatial wavefields at selected frequencies need to be extracted and stored, rather than the complete time-domain wavefield sequence. The precomputed wavefields remain fixed during subsequent network optimization and are used to evaluate physical consistency between the auxiliary velocity predictions and the corresponding wavefields.

For the 2-D constant-density acoustic wave equation, the velocity model and wavefield satisfy

$$\frac{1}{m^2}\frac{\partial^2 u}{\partial t^2} - \nabla^2 u = q, \tag{10}$$

where $m$ denotes velocity, $u$ the wavefield, and $q$ the source term. Fourier transformation with respect to time yields the frequency-domain Helmholtz equation:

$$\nabla^2 U + \frac{\omega^2}{m^2} U + Q = 0, \tag{11}$$

where $U$ and $Q$ are the Fourier transforms of the wavefield and source term, respectively.

For the $k$th auxiliary sample, the precomputed wavefield $U_{k,s,f}$ corresponds to the auxiliary reference velocity model $m_{a,k}$. During online optimization, the wavefield is held fixed, while the velocity in the equation is replaced by the auxiliary velocity prediction $\widehat{m}_k$ generated by the velocity-model network. Using a standard five-point discrete Laplacian $\Delta_h$, we define the corresponding Helmholtz residual in source-free regions as

$$R_{k,s,f} = \Delta_h U_{k,s,f} + \frac{\omega_f^2}{\widehat{m}_k^2} U_{k,s,f}. \tag{12}$$

Because the frequency-domain wavefield is complex-valued, physical consistency requires both the real and imaginary parts of the residual to approach zero, that is, $\mathrm{Re}(R) \rightarrow 0$ and $\mathrm{Im}(R) \rightarrow 0$. The physical meaning of this residual can be further understood from the difference between the auxiliary prediction and its reference model. Let $R_{k,s,f}^{a}$ be the reference residual obtained by substituting the auxiliary reference velocity model $m_{a,k}$ into the same discrete equation. We then have

$$R_{k,s,f} - R_{k,s,f}^{a} = \omega_f^2 U_{k,s,f} \left( \frac{1}{\widehat{m}_k^2} - \frac{1}{m_{a,k}^2} \right). \tag{13}$$

When the discrete residual of the reference wavefield is sufficiently small, the squared magnitude of the Helmholtz residual approximately satisfies

$$|R_{k,s,f}|^2 \approx \omega_f^4 |U_{k,s,f}|^2 \left( \frac{1}{\widehat{m}_k^2} - \frac{1}{m_{a,k}^2} \right)^2. \tag{14}$$

Equation 14 illustrates the physical relationship between the Helmholtz residual and velocity-model discrepancies for fixed auxiliary wavefields. Unlike a direct evaluation of velocity-model error, this residual weights the difference in squared slowness between the predicted and reference models according to frequency and the spatial distribution of the wavefield. Evaluating equation residuals across auxiliary models, sources, frequencies, and spatial grid points therefore provides a wavefield-weighted consistency constraint on the shared network mapping without recomputing wavefields for the auxiliary velocity predictions at every iteration.

Wavefield amplitudes vary among auxiliary samples, sources, and frequencies, potentially leading to substantial variations in the numerical scale of an unnormalized squared residual loss. To reduce the influence of these scale differences on joint optimization, we normalize the residual using the energy of the equation terms. Let $B$ denote a randomly sampled auxiliary minibatch at each iteration, and let $\langle \cdot \rangle_{\mathcal{B}}$ represent averaging over the current minibatch, sources, frequencies, and valid spatial grid points. The normalized Helmholtz residual loss is defined as

$$E = \mathrm{sg}\left[ \left\langle |\Delta_h U|^2 + \left| \frac{\omega^2}{\widehat{m}_k^2} U \right|^2 \right\rangle_{\mathcal{B}} \right],$$

$$L_r = \frac{\left\langle [\mathrm{Re}(R)]^2 + [\mathrm{Im}(R)]^2 \right\rangle_{\mathcal{B}}}{\max(E, \varepsilon)}, \tag{15}$$

where $\mathrm{sg}(\cdot)$ denotes the stop-gradient operation and $\varepsilon$ is a numerical stabilization constant that prevents the denominator from becoming too small. This normalization is designed to reduce differences in residual scale among auxiliary minibatches. Gradients are not propagated through the normalization factor, so network updates are driven by changes in the equation residual rather than by reducing the loss through changes in the denominator.

Although the Helmholtz residual loss constrains auxiliary velocity predictions through the physical relationship between wavefields and velocity parameters, Equation 14 shows that the strength of the constraint depends on the spatial distribution and amplitude of the wavefield. In regions of weak wavefield amplitude, even substantial differences between predicted and reference velocities can produce relatively small equation residuals. The physical residual alone may therefore be insufficient to ensure accurate reconstruction of auxiliary models throughout the spatial domain.

To complement the physical consistency constraint, we introduce a model-space consistency loss that directly evaluates the discrepancy between the auxiliary velocity predictions and their corresponding reference models:

$$L_m = \frac{1}{K_b N_g} \sum_{k \in \mathcal{B}} \left\| \frac{\widehat{m}_k - m_{a,k}}{10^3} \right\|_2^2, \tag{16}$$

where $K_b$ is the auxiliary minibatch size and $N_g$ is the number of spatial grid points in a velocity model. When velocities are expressed in $m/s$, the factor $10^3$ converts velocity differences to the $km/s$ scale. Unlike direct spatial smoothing of the target velocity model, this loss constrains the shared network mapping through reconstruction of reference models from auxiliary inputs, providing a model-space constraint independent of local wavefield amplitudes. The two auxiliary losses thus complement each other by enforcing wavefield-dependent physical consistency and velocity reconstruction over the entire model domain.

Combining the target data misfit defined in the preceding section with the two auxiliary consistency losses yields the composite objective function:

$$L = L_d + \lambda_1 L_r + \lambda_2 L_m \tag{17}$$

where $\lambda_1$ and $\lambda_2$ control the relative contributions of the physical and model-space consistency losses, respectively, to joint optimization. Because the target and auxiliary branches share network parameters, the gradient of the overall objective function with respect to these parameters can be expressed as

$$\nabla_\theta L = \nabla_\theta L_d + \lambda_1 \nabla_\theta L_r + \lambda_2 \nabla_\theta L_m. \tag{18}$$

As shown in Figure 2b, the target branch imposes observational constraints through differentiable forward modeling and waveform-misfit minimization, whereas the auxiliary branch imposes additional constraints on shared network parameters through physical and model-space consistency losses. Although the auxiliary losses do not act directly on the target velocity prediction, they affect its reconstruction through updates to the shared parameters. Moreover, because the auxiliary wavefields are computed offline, the wave equation need not be solved repeatedly for auxiliary models during online optimization.

In the following section, we use synthetic Marmousi experiments to investigate the effects of warm-start initialization and auxiliary consistency constraints on inversion results. Section 4 further examines the use of auxiliary models in ambient noise full waveform inversion.

# 3 Synthetic Experiments

We conduct acoustic FWI experiments with the 2-D Marmousi velocity model (Versteeg, 1994) to evaluate the proposed approach for complex subsurface structures under different acquisition conditions. The Marmousi model contains intricate dipping strata, fault offsets, and interfaces with pronounced velocity contrasts, making it suitable for assessing the recovery of velocity structures at different spatial scales.

We first compare inversions initialized with a network-predicted initial model and a Gaussian-smoothed model to examine the influence of the initial model on velocity recovery and convergence behavior. We then compare inversions with and without auxiliary consistency constraints under different source configurations to investigate the role of auxiliary models when seismic data coverage is limited. Finally, we examine the sensitivity of inversion to noise in the seismic data and starting-model quality.

## 3.1 Experimental Setup

Following the computational domain adopted by Sun et al. (2023), we subsample the original $376 \times 1{,}151$ Marmousi velocity grid by a factor of four in both depth and horizontal directions, yielding a $94 \times 288$ reference grid with a spacing of 15 m in both directions and a domain of approximately 4.3 km × 1.4 km. To examine the influence of acquisition coverage, we consider four configurations with 1, 4, 7, and 13 sources. In the 13-source configuration, sources are evenly distributed between 0.30 and 3.90 km along the horizontal direction at 300-m intervals.

All configurations use the same array of 288 receivers spaced at 15 m. The source and receiver depths are 15 and 30 m, respectively.

Using the differentiable finite-difference framework of Sun et al. (2023), we generate synthetic seismograms by solving the 2-D acoustic wave equation. Spatial derivatives are discretized using second-order finite differences, with a free-surface boundary at the top of the model and 15-grid-point absorbing layers on the sides and bottom. We use a Ricker wavelet with a dominant frequency of 8 Hz. The time-step size is 1.9 ms, and each trace contains 1,000 time samples. Synthetic observations and subsequent inversions use identical acquisition geometries and numerical forward-modeling settings.

The quality of the initial model is a major factor influencing convergence behavior and velocity recovery in FWI. To evaluate the warm-start strategy described in Section 2.1, we compare two initial models: one predicted directly by the pretrained inverse network from target seismograms and source locations, and another obtained by Gaussian smoothing of the reference velocity model. The latter is a common initialization strategy in synthetic FWI experiments (Wang et al., 2020; Sun et al., 2023; Wang et al., 2024). However, it requires prior knowledge of the true velocity model, whereas the proposed initialization strategy predicts a initial velocity model directly from seismic observations without smoothing the true model.

To enable the inverse network to extract velocity information from diverse seismic records, we construct a supervised training data set comprising 20,000 velocity models: 16,500 BP-derived models, 600 Overthrust-derived models, 1,200 augmented Marmousi models, 1,100 procedurally generated models, and 600 hybrid models. The different classes exhibit varying layer geometries, interfaces, and velocity contrasts, with representative examples shown in Figure 3a. Ten synthetic shot gathers are generated for each velocity model, yielding 200,000 gathers in total. The inverse network extracts features from each gather separately and aggregates features across gathers to predict the corresponding velocity model. During training, 1–10 gathers are randomly selected as network inputs, enabling the network to accommodate a variable number of shots. The training and validation sets comprise 18,000 and 2,000 velocity models, respectively. After training, the inverse-network parameters remain fixed during subsequent inversion.

As acquisition coverage decreases, optimization based solely on the target waveform misfit may provide insufficient constraints on some subsurface structures. To assess the auxiliary consistency constraints introduced in Section 2.2, we construct a separate auxiliary velocity-model library containing 3,498 models, including 1,998 procedurally generated models from six classes and 1,500 BP-derived models (Figure 3b). Following the selection strategy in Figure 2, we randomly sample 600 candidates and retain 300 models based on waveform misfit for each acquisition configuration, allowing the auxiliary ensemble to adapt to the target observations. For the 1-, 4-, and 7-source configurations, records with 1,500 time samples are used for auxiliary-model selection. Wavefields for the selected models are precomputed for four auxiliary sources, and complex-valued wavefields at 3, 5, 8, 12, and 18 Hz are extracted to construct the Helmholtz residual loss.

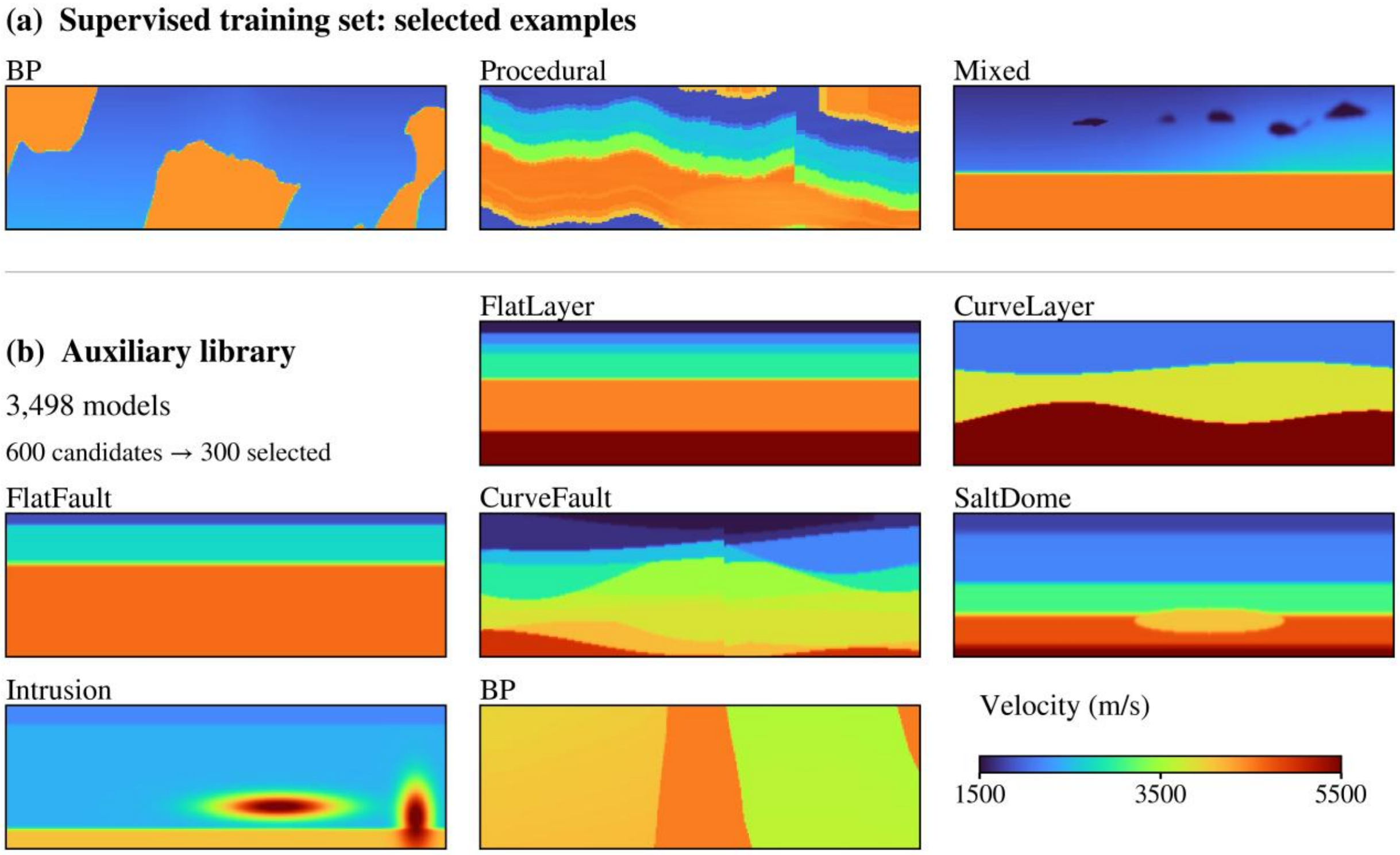

Figure 3. Representative velocity models from the supervised and auxiliary model libraries. (a) Selected examples of velocity models used for offline training of the inverse network. (b) Examples of six procedural model classes and BP-derived models used for auxiliary consistency constraints. For each acquisition configuration, 300 auxiliary models are selected from 600 randomly sampled candidates according to their waveform misfit. All models are displayed using a common velocity scale of 1,500–5,500 m/s.

The two model libraries serve distinct purposes: supervised training of the inverse network and auxiliary consistency constraints during iterative inversion. Some velocity models are shared between the libraries.

To distinguish the effects of initialization and auxiliary consistency, all principal inversion experiments use the same residual U-Net parameterization and optimization settings, with updates through iteration 1,500. The Helmholtz and model-space consistency loss weights in the principal experiments are 0.20 and 0.02, respectively; we also examine different combinations of loss weights. Table 1 summarizes the numerical, training, and inversion settings.

Table 1. Numerical and training settings for the Marmousi experiments.

| Quantity | Setting |
| --- | --- |
| Model grid and spacing | 94 × 288; 15 m |
| Source and receivers | 8-Hz Ricker wavelet; 288 receivers |
| Source counts | 1, 4, 7, and 13 |
| Target-data time sampling | 1.9 ms; 1,000 samples |
| Boundaries | Free surface; 15-point absorbing layers on sides and bottom |
| Velocity network | Residual U-Net; base width 32; 5.51 million parameters |
| Inverse network | Shared shot encoder and set aggregation; 10.70 million parameters |
| Training data | 20,000 models and 200,000 gathers; 18,000/2,000 model split |
| Inverse-network training | AdamW; 60 epochs; initial learning rate 0.001 |
| Iterative inversion | Adam; 1,501 updates (last index 1,500); initial learning rate 0.0001 |
| Auxiliary-model selection | Randomly sample 600 of 3,498; retain 300 by waveform misfit |
| Stored auxiliary wavefields | 300 models × 4 sources × 5 frequencies |
| Principal auxiliary weights | Helmholtz: 0.20; model space: 0.02 |
| Online experiment size | 24 principal runs + 4 controls; 42,028 updates; 29.33 cumulative single-GPU hours (not elapsed wall time) |

We quantify the accuracy of the reconstructed velocity models using the root-mean-square error (RMSE):

$$\text{RMSE} = \sqrt{\frac{1}{N_m} \sum_{i=1}^{N_m} \left(m_i - m_i^{\text{ref}}\right)^2}.$$

where $N_m$ is the total number of spatial grid points, and $m_i$ and $m_i^{\text{ref}}$ are the inverted and reference velocities at the $i$th grid point, respectively.

All inversion experiments are performed on a server equipped with two NVIDIA GeForce RTX 5090 GPUs, with a single GPU used for each run. The 24 experiments with auxiliary consistency constraints and four sparse-acquisition control runs involve a total of 42,028 parameter updates, corresponding to approximately 29.33 cumulative single-GPU hours.

## 3.2 Effect of Warm-Start Initialization

We first examine the effect of the initial model on inversion performance for the 13-source configuration, which has the largest number of sources. The Gaussian-smoothed initial model and the initial model predicted by the trained inverse network are supplied separately to the residual U-Net. FWI is performed using identical observations, optimization settings, and auxiliary consistency constraints to obtain the respective final velocity models.

To assess the fit to the observations in data space, Figure 4 presents observed seismograms for three representative sources at 0.30, 2.10, and 3.90 km, together with seismograms reconstructed from the FWI results obtained with the smoothed and learned initial models.

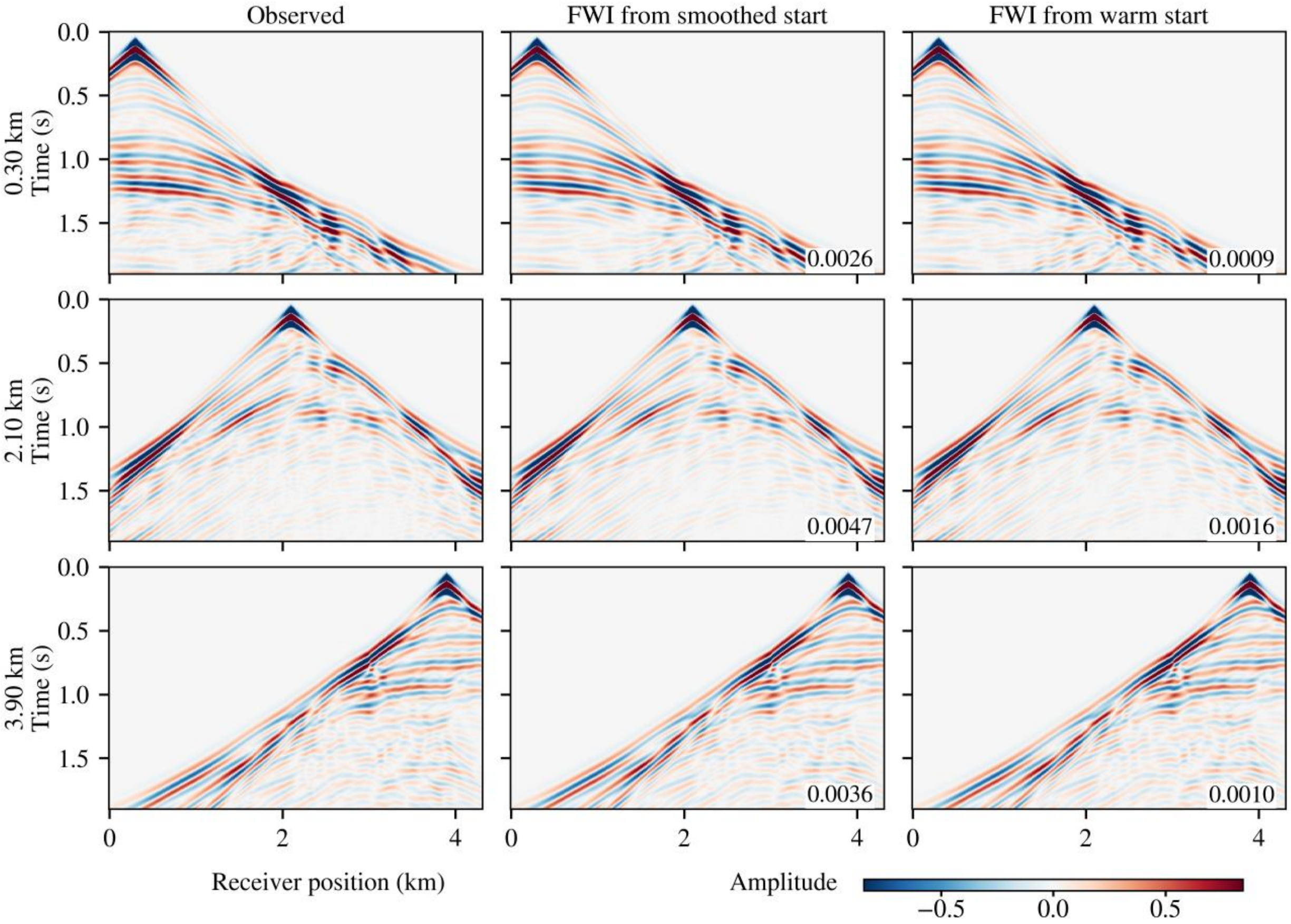

Figure 4. Waveform fitting at three representative sources of the 13-source Marmousi experiment. The three columns show the observed records, the reconstructed records from FWI with a smoothed start, and those from FWI with a warm start, respectively. The predicted records are calculated using the corresponding inversion models shown in Figure 5. All panels share a common symmetric amplitude scale. The annotated values indicate the ratio of residual energy to observed waveform energy for each source.

Both inversions reproduce the principal arrivals and reflection features in the observed waveforms. For the three sources shown, the normalized waveform misfits for the inversion from the smoothed initial model are 0.0026, 0.0047, and 0.0036, respectively, compared with 0.0009, 0.0016, and 0.0010 for the warm-start inversion. Thus, the warm-start inversion provides a better fit to the observed seismograms for these three sources.

Figure 5 compares the initial model predicted directly by the inverse network, the Gaussian-smoothed reference model, and their corresponding inversion results. The Gaussian-smoothed model retains only the background velocity trend, with the original stratigraphic structures barely discernible. In contrast, the learned initial model reproduces not only the overall increase in velocity with depth but also lateral variations in the curved strata at the center of the model and some deep high-velocity structures. However, thin-layer interfaces and local abrupt velocity changes are not fully resolved by direct prediction. The RMSE of the learned initial model is 375.2 m/s, indicating that the inverse network extracts substantial structural information from the observed seismograms to initialize iterative inversion.

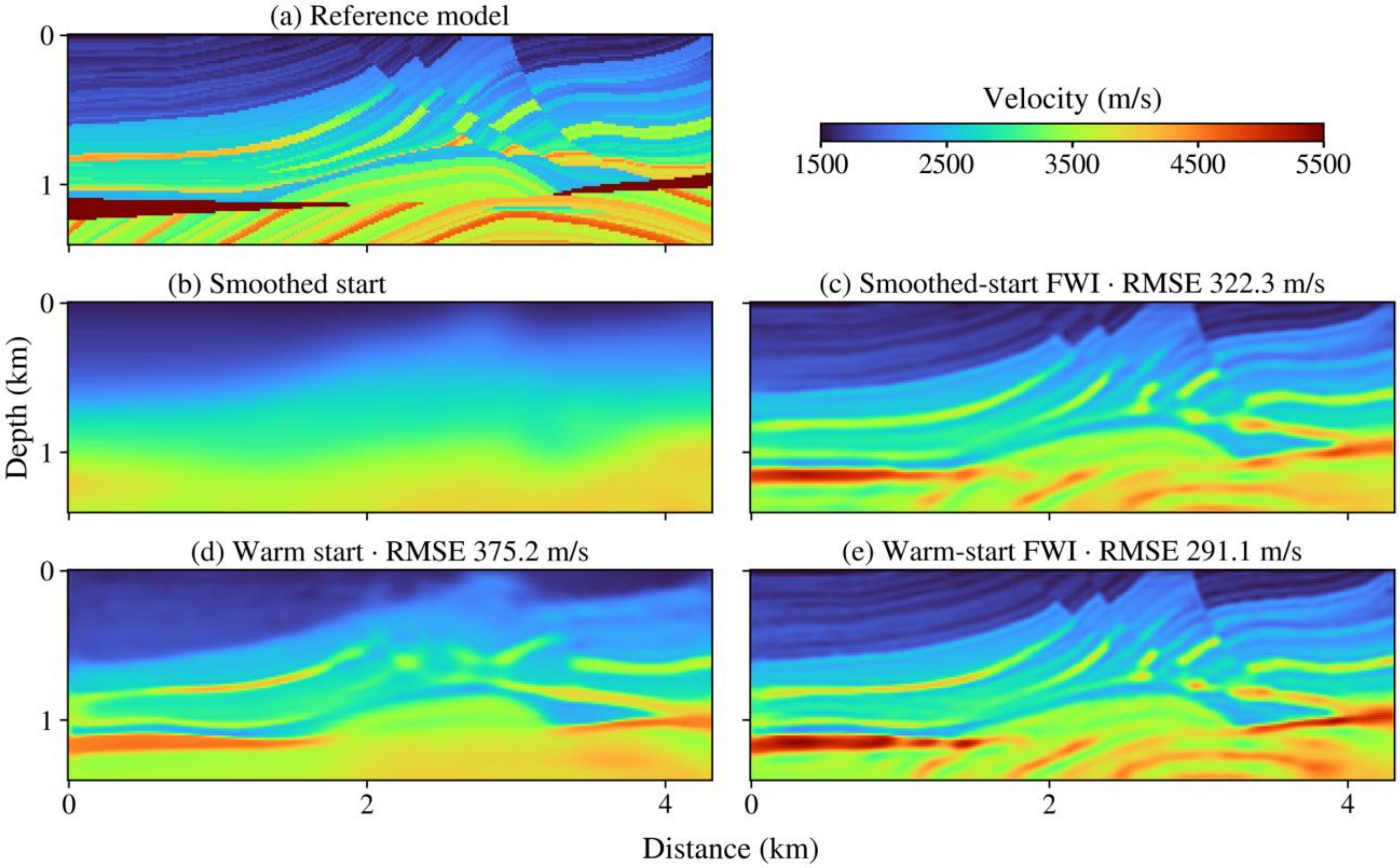

Figure 5. Marmousi velocity reconstruction from smoothed and warm starts using 13 sources. (a) Reference velocity model. (b, c) Smoothed initial model and its corresponding FWI result. (d, e) Initial model predicted by the trained inverse network and its corresponding FWI result. Both inversions use identical Helmholtz and model-space consistency weights of 0.20 and 0.02, respectively. The displayed inversion models are selected by the minimum total objective, and the annotated RMSE values are calculated from the corresponding velocity arrays.

Waveform-based optimization progressively refines the initially blurred dipping strata and central interfaces in the learned initial model and improves the geometry and velocity contrasts of deep high-velocity units. The inversion from the smoothed initial model also recovers the principal layered structures, but discrepancies remain in the reconstruction of some dipping interfaces and thin high-velocity layers at depth. For the inversion models selected by the minimum total objective function, the full-grid RMSEs are 291.1 m/s for the warm start and 322.3 m/s for the smoothed start. These results indicate that the background velocity and lateral structural information in the learned initial model provide a favorable basis for waveform optimization, while subsequent iterative inversion refines structures that are not adequately resolved by direct prediction.

In addition to the accuracy of the final velocity model, the initial model influences the convergence of iterative inversion. Figure 6 shows the evolution of velocity RMSE and normalized target waveform misfit with the number of parameter updates and elapsed online computational time for the two initialization strategies.

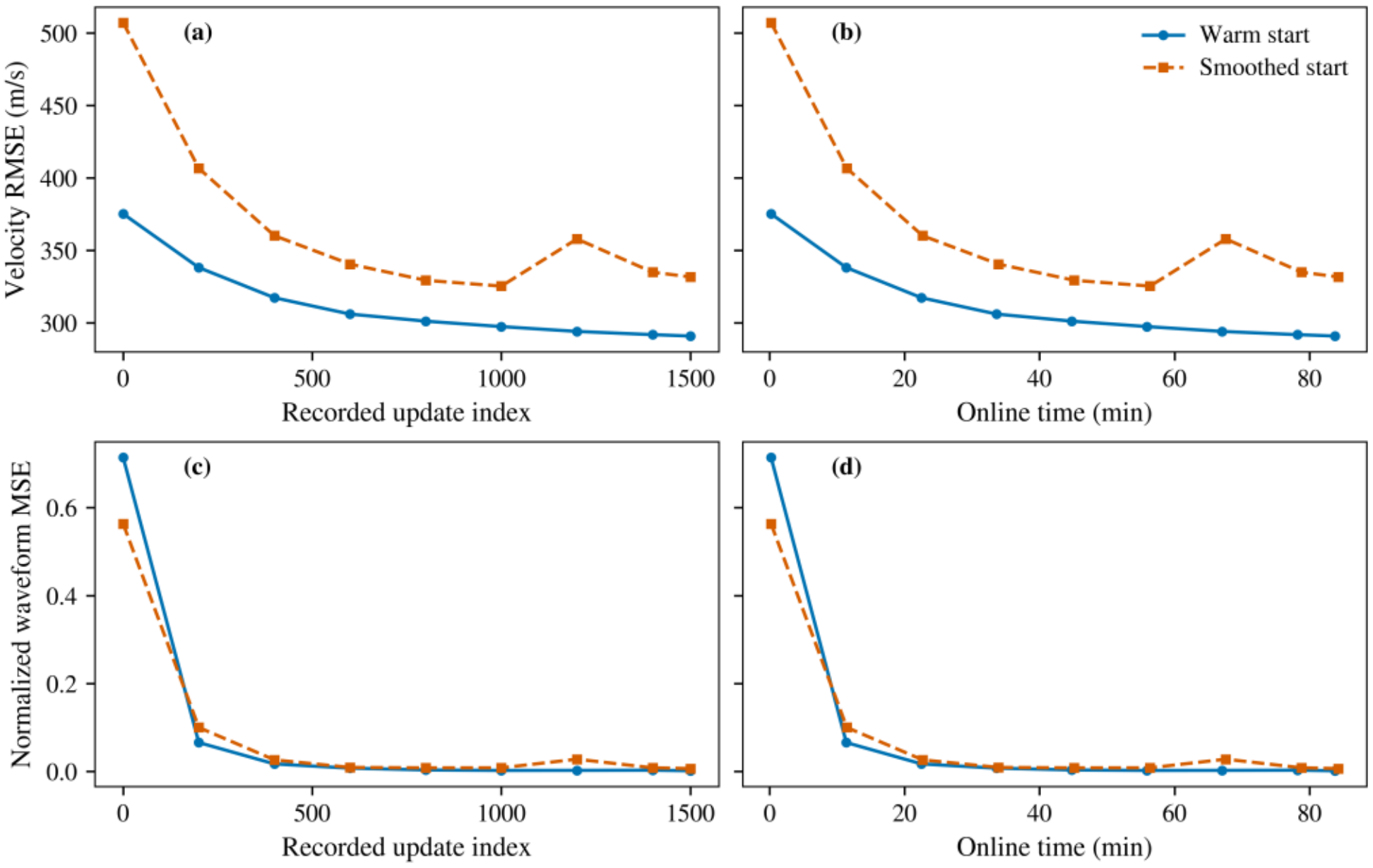

Figure 6. Velocity RMSE and target-waveform misfit versus recorded update index and elapsed online time. Misfit is the logged target MSE divided by the mean squared amplitude of the 13 observed gathers; auxiliary penalties are excluded. Points are recorded evaluations. Time excludes pretraining and offline auxiliary preparation.

For the warm start, the velocity RMSE decreases rapidly during the early iterations and gradually stabilizes as local velocity structures are refined. The inversion from the smoothed initial model requires more parameter updates to attain a comparable model error and exhibits some fluctuations at later iterations. Notably, despite its lower initial velocity RMSE, the learned initial model has a larger initial waveform misfit than the smoothed model. This illustrates that proximity to the reference velocity model does not necessarily correspond to a smaller initial waveform misfit. The waveform misfits decrease rapidly for both initialization strategies, whereas the warm-start inversion maintains a smaller velocity-model error during subsequent iterations.

To further evaluate the effect of starting-model quality across acquisition configurations, Table 2 compares initial model errors and model errors at the final iteration under a fixed iteration budget for the two initialization strategies. All inversions use identical network parameterization, optimization settings, and auxiliary loss weights.

Table 2. Initial and final-iteration RMSE (m/s). Final-iteration values are from recorded iteration 1,500, with auxiliary weights of 0.20 and 0.02.

| Sources | Warm model | FWI from warm start | Smoothed initial model | FWI from smoothed start |
| --- | --- | --- | --- | --- |
| 1 | 469.1 | 436.6 | 509.3 | 476.7 |
| 4 | 432.4 | 320.3 | 509.3 | 328.6 |
| 7 | 384.7 | 294.4 | 509.3 | 332.5 |
| 13 | 375.2 | 290.8 | 509.3 | 331.6 |

With warm-start initialization, final-iteration RMSEs for the 1-, 4-, 7-, and 13-source configurations are 436.6, 320.3, 294.4, and 290.8 m/s, respectively. The largest reduction in error occurs between the 1- and 4-source configurations, whereas the 7- and 13-source configurations yield comparable reconstruction accuracy. In contrast, final-iteration RMSEs for the smoothed-start inversions with 4, 7, and 13 sources remain within 329–333 m/s, without a systematic decrease as the source count increases. This difference indicates that inversion accuracy is jointly influenced by the initial model and acquisition geometry.

Although learned initialization yields smaller model errors at the final iteration than smoothed initialization for all four acquisition configurations, errors for both strategies remain substantially larger for the single-source configuration than for the other configurations. Improving the initial model therefore facilitates velocity reconstruction but does not fully compensate for insufficient constraints arising from limited seismic observations.

### 3.3 Effect of Auxiliary Consistency Under Sparse Acquisition

The preceding results show that although the inverse network provides a suitable initial model, some subsurface velocity structures remain poorly resolved when seismic data coverage is limited. To assess the role of the auxiliary consistency constraints described in Section 2.2 under these conditions, we consider two sparse acquisition configurations, with one and four sources, and perform paired inversions with and without auxiliary consistency constraints for both learned and smoothed initial models. Each pair uses identical initial models, acquisition geometries, network parameterization, random seeds, and optimization settings, differing only in whether the Helmholtz and model-space consistency losses are included.

Figure 7 shows the reconstructed velocity models for the two acquisition configurations with warm-start initialization. With one source, inversion based solely on the target waveform misfit recovers the principal background velocity trend and some layered structures. Nevertheless, substantial discrepancies from the reference model remain in the continuity of the central dipping strata, the geometry of deep high-velocity units, and local velocity contrasts. In particular, lateral variations in the central strata and thin high-velocity layers at depth are incompletely resolved. Incorporating auxiliary consistency constraints enhances velocity contrasts in the central curved strata and adjacent interfaces and yields a clearer spatial distribution of some deep high-velocity structures, reducing the model RMSE from 503.5 to 436.6 m/s. However, some local structures at depth remain poorly recovered, indicating that auxiliary constraints provide complementary information but cannot fully compensate for limited acquisition coverage.

For the four-source configuration, the additional observations enable the inversion without auxiliary constraints to recover more complete layered structures, with clearer spatial distributions of the central dipping strata and deep high-velocity units than in the single-source case. Incorporating auxiliary consistency constraints further improves the continuity of some dipping interfaces and the velocity contrasts of thin high-velocity layers at depth. In particular, deep high-velocity structures on the left side of the model are closer to those in the reference model, and the RMSE decreases from 347.3 to 320.3 m/s. Compared with the single-source configuration, the structural changes induced by auxiliary constraints are more localized in the four-source case, but the resulting subsurface velocity structure is more completely recovered.

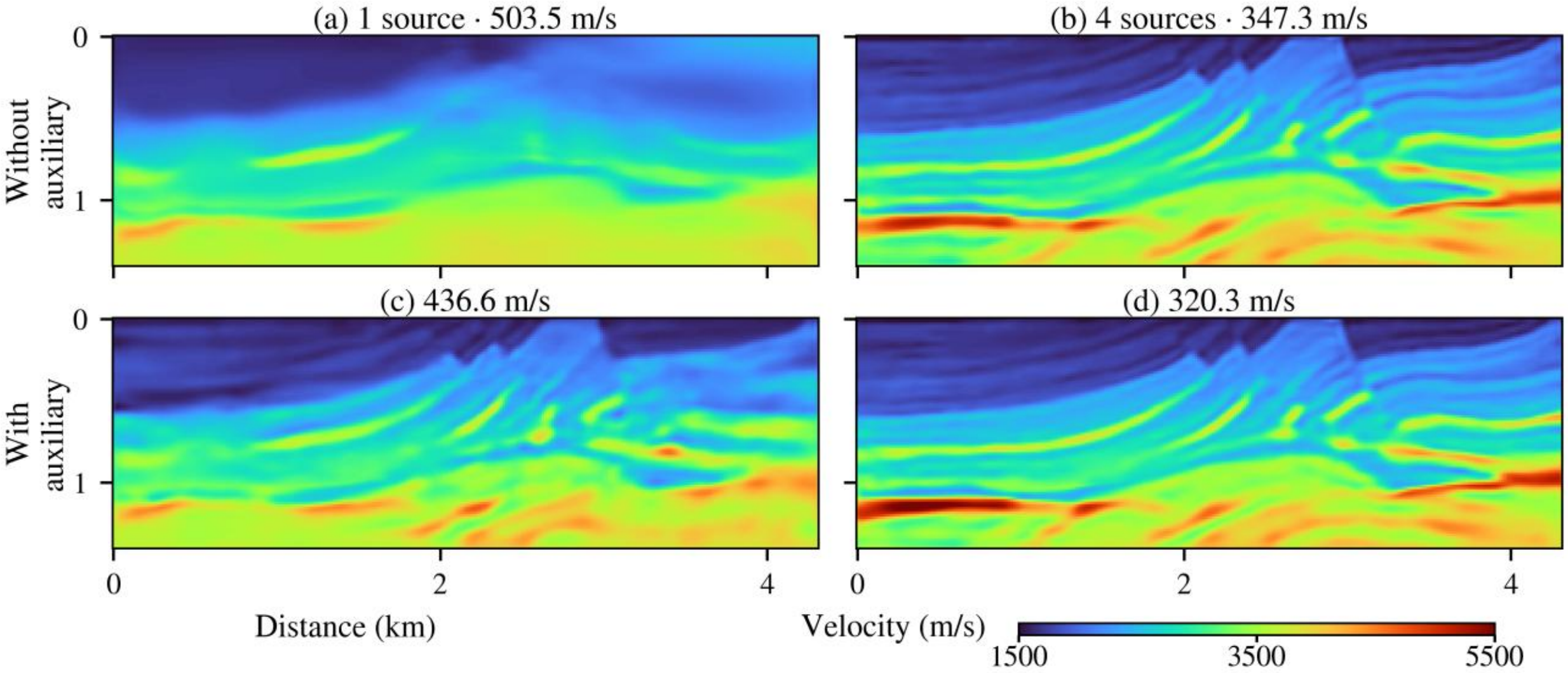

Figure 7. Spatial effect of auxiliary consistency on Marmousi velocity reconstruction from identical warm-start models for one and four sources. The left and right columns correspond to one and four sources, respectively. The top and bottom rows compare inversion results without and with auxiliary consistency. The annotated values indicate the full-grid velocity RMSE. All panels share a common velocity scale.

These results indicate that when observational information is limited, auxiliary consistency constraints provide additional model constraints and improve the recovery of structures that are difficult to resolve using the target waveform misfit alone. With increasing acquisition coverage, the target waveforms themselves provide more structural information, and auxiliary constraints primarily refine local velocity features in this example.

Table 3 summarizes the final-iteration RMSEs and minimum RMSEs recorded during iteration for the four paired experiments.

Table 3. Auxiliary-consistency comparisons. Errors are in m/s. The best values are the minima among recorded checkpoints, rather than values selected by the training objective.

| Sources | Starting model | Final, without auxiliary | Final, with auxiliary | Reduction (%) | Best recorded, without / with |
| --- | --- | --- | --- | --- | --- |
| 1 | Warm | 503.51 | 436.62 | 13.3 | 454.16 / 436.62 |
| 1 | Smoothed | 484.70 | 476.68 | 1.7 | 484.70 / 476.68 |
| 4 | Warm | 347.26 | 320.33 | 7.8 | 347.26 / 320.33 |
| 4 | Smoothed | 360.67 | 328.62 | 8.9 | 347.97 / 325.27 |

Under the same iteration budget, all configurations yield smaller model errors at the final iteration when auxiliary consistency constraints are included. For the learned initial models, the errors decrease by approximately 13.3% and 7.8% for one and four sources, respectively; the corresponding reductions for the smoothed initial models are approximately 1.7% and 8.9%. The improvement varies substantially across experiments, indicating that the effectiveness of auxiliary constraints depends on both acquisition geometry and the initial model. Compared with inversion using the target waveform misfit alone, auxiliary consistency requires additional evaluations of auxiliary model predictions and consistency losses. For the present 1- and 4-source experiments, the online inversion time with auxiliary constraints is approximately 2.5–3.5 times that of the corresponding inversion without auxiliary constraints. The principal benefit of auxiliary consistency is therefore improved reconstruction accuracy under limited seismic data coverage through additional model constraints.

Overall, auxiliary consistency constraints improve velocity reconstruction for the sparse acquisition configurations considered and mitigate the increase in model error at later iterations in some experiments. The extent of improvement nevertheless depends on the initial model and acquisition geometry, and the constraints incur additional online computational cost. The following section examines sensitivity to noise in the seismic data and starting-model quality.

### 3.4 Sensitivity to Data Noise and Starting Models

Noise in field seismic observations can further affect waveform inversion performance. To investigate the effect of noise on iterative inversion, we add independent Gaussian noise to the original synthetic observations for the 13-source configuration. The prescribed noise standard deviation is four times the standard deviation of the entire noise-free data set, yielding an actual signal-to-noise ratio (SNR) of approximately −12.05 dB. To isolate the influence of noise in the target observations, the noisy and noise-free experiments use identical learned initial models, auxiliary ensembles, loss weights, and iteration settings. Both the initial model and auxiliary ensemble are obtained from noise-free observations; only the observations used to evaluate the target waveform misfit are changed.

Figure 8 presents velocity reconstructions under different observational and initialization conditions. For noise-free data, inversion from the learned initial model with auxiliary consistency constraints recovers the central dipping strata and some deep high-velocity structures, yielding a final-iteration RMSE of 296.2 m/s. When the target observations are strongly contaminated by noise, the inversion retains the principal layered structures, lateral variations of the central strata, and some deep high-velocity units, although the continuity of local interfaces is degraded and more pronounced local velocity anomalies emerge at depth. The final-iteration RMSE increases to 321.6 m/s. Despite the degradation in reconstruction accuracy, the model error of the noisy inversion remains smaller than the 375.2 m/s error of the common initial model. Thus, given the initial model and auxiliary ensemble, iterative inversion retains some capacity to recover velocity structures in the presence of substantial noise.

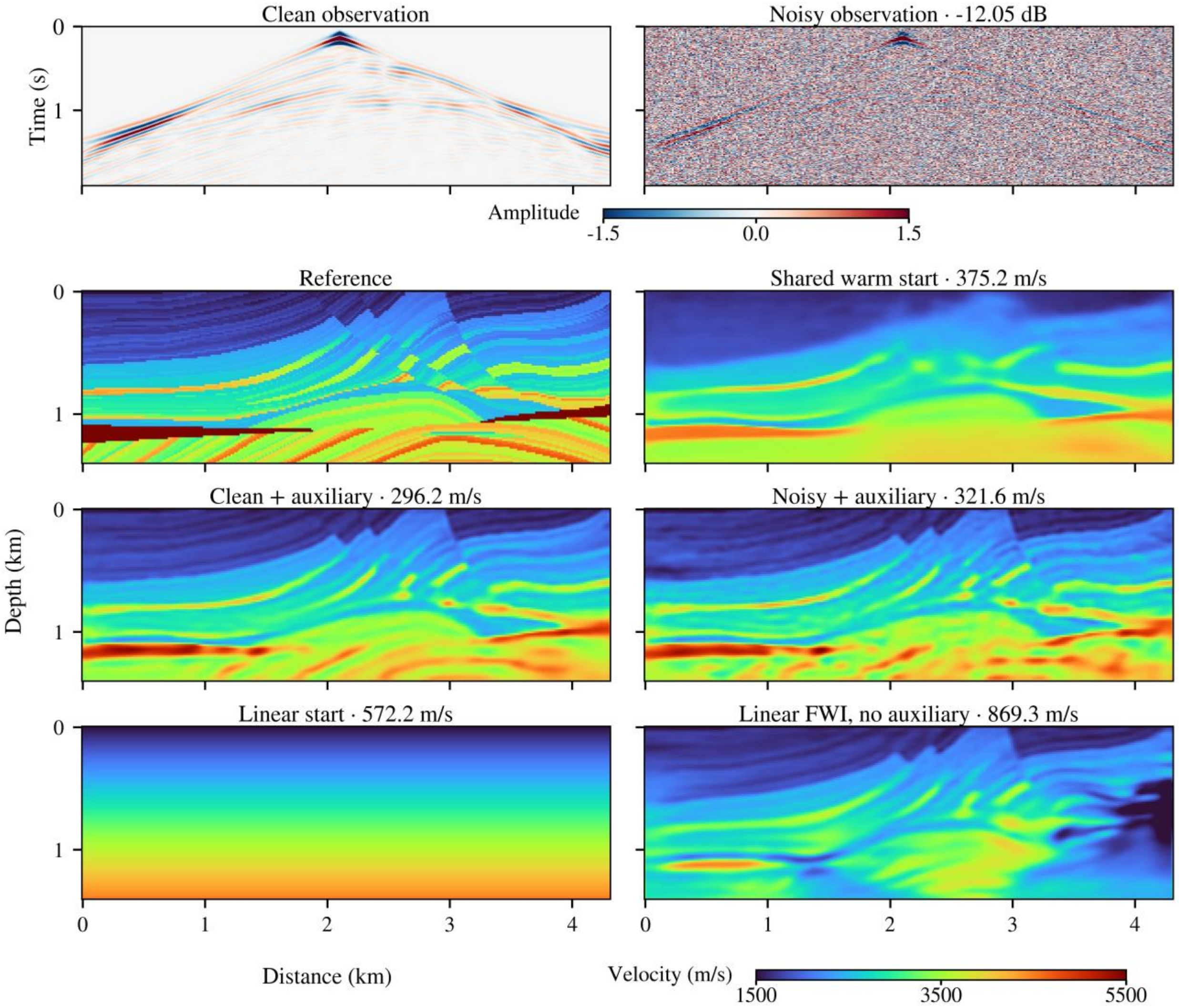

Figure 8. Noise and starting-model sensitivity at 13 sources. The two observed gathers at 2.10 km share an amplitude scale without separate normalization; the reported SNR is for the entire contaminated acquisition. The clean and noisy auxiliary inversions use the same warm-start model and auxiliary pool obtained from noise-free observations. The linear-start control uses clean observations without auxiliary terms. Model labels give full-grid RMSE for the displayed arrays.

In addition to data quality, the background velocity and lateral structural information contained in the initial model influence the inversion outcome. To examine sensitivity to starting-model quality, we perform control inversions without auxiliary consistency constraints for the noise-free 13-source configuration using three initial models: the learned model, the Gaussian-smoothed model, and a velocity model varying linearly with depth. The warm-start and smoothed-start inversions attain final-iteration RMSEs of 300.1 and 318.9 m/s, respectively, both smaller than their respective initial errors. In contrast, although the inversion from the linear initial model recovers some shallow layered structures and central dipping strata, it fails to accurately recover deep high-velocity units and produces a low-velocity structure on the right side that differs substantially from the reference model. The model error increases from 572.2 to 869.3 m/s. These results indicate that even with relatively dense acquisition coverage, a initial model lacking suitable background velocity and lateral structural information can cause waveform optimization to deviate from the true velocity structure.

Overall, warm-start initialization and auxiliary consistency constraints provide initial structural information and additional model constraints, respectively. Warm-start initialization allows iterative inversion to begin from a model closer to the true velocity structure, whereas auxiliary consistency improves the reconstruction of some structures that are difficult to resolve from limited target observations alone. The effectiveness of auxiliary models depends on the loss weights, ensemble composition, and target observational conditions, and a suitable initial model remains important for accurate reconstruction. Because the initial model and auxiliary ensemble in the noise experiment are derived from noise-free observations, the results primarily characterize the sensitivity of the iterative inversion stage to noise in the seismic data rather than the end-to-end robustness of the entire framework to noisy observations.

The synthetic results provide a basis for using existing velocity models to construct auxiliary constraints in field-data inversion. In the following section, we investigate this strategy in an application to ambient noise full waveform inversion.

# 4 Application to Ambient Noise Full Waveform Inversion

The synthetic experiments examined the effects of warm-start initialization and auxiliary consistency constraints on velocity reconstruction. To investigate the applicability of the proposed approach to field-data inversion, we now apply auxiliary-model constraints to ambient noise full waveform inversion in the northern Los Angeles basins of southern California. Unlike the synthetic experiments, this application uses existing regional velocity models for initialization and the elastic HNO provided by Zou et al. (2025) for forward modeling, allowing us to investigate how existing regional velocity information can be incorporated into velocity reconstruction from field seismic observations.

## 4.1 Study Area, Data, and Inversion Setup

The data are from the BASIN seismic experiment in southern California, which deployed 758 three-component seismic nodes along 10 linear nodal arrays and recorded approximately one month of ambient noise. We use the approximately 81-km-long SB1 profile, which crosses the San Gabriel and Chino basins from west to east and samples basins with varying sediment thicknesses and subsurface velocity structures. Figures 9a and 9b show the study region and station distribution, respectively. Station coordinates are obtained from the network archive published by Persaud (2019) and matched to the 234 along-profile stations in the processed data set of Zou et al. (2025).

We use the vertical–vertical (ZZ) and vertical–radial (ZR) cross-correlation records made available by Zou et al. (2025). The processed data contain 234 virtual sources and 234 receiver locations, with dimensions of $234 \times 234 \times 5{,}001$ for each component. We use these processed data directly without repeating the cross-correlation and stacking of the original ambient noise records. For inversion, we retain the positive-lag window of 0–40 s, resample the records at 0.1-s intervals, and apply a phase correction of $-\pi/4$. The frequency band is 0.2–0.5 Hz, and only records with source–receiver offsets greater than 5 km are retained. To reduce the influence of uncertainties in cross-correlation amplitudes, the observed and predicted complex spectra are normalized to unit amplitude when evaluating waveform misfit. Figure 9c shows the observed ZZ and ZR records for a representative virtual source.

Several geophysical studies have investigated the subsurface velocity structure and basin geometry in this region. Li et al. (2023) constructed a regional 3-D S-wave velocity model of the San Gabriel, Chino, and San Bernardino basins using ambient noise cross-correlations and surface-wave dispersion. Villa et al. (2023) combined seismic, gravity, and borehole observations to obtain 3-D basin depths and the geometry of the sediment–basement interface. Zou et al. (2025) subsequently performed ambient noise FWI using a Helmholtz neural operator and obtained P- and S-wave velocity structures along SB1. These results provide a basis for constructing starting and auxiliary velocity models and for comparing subsequent inversion results.

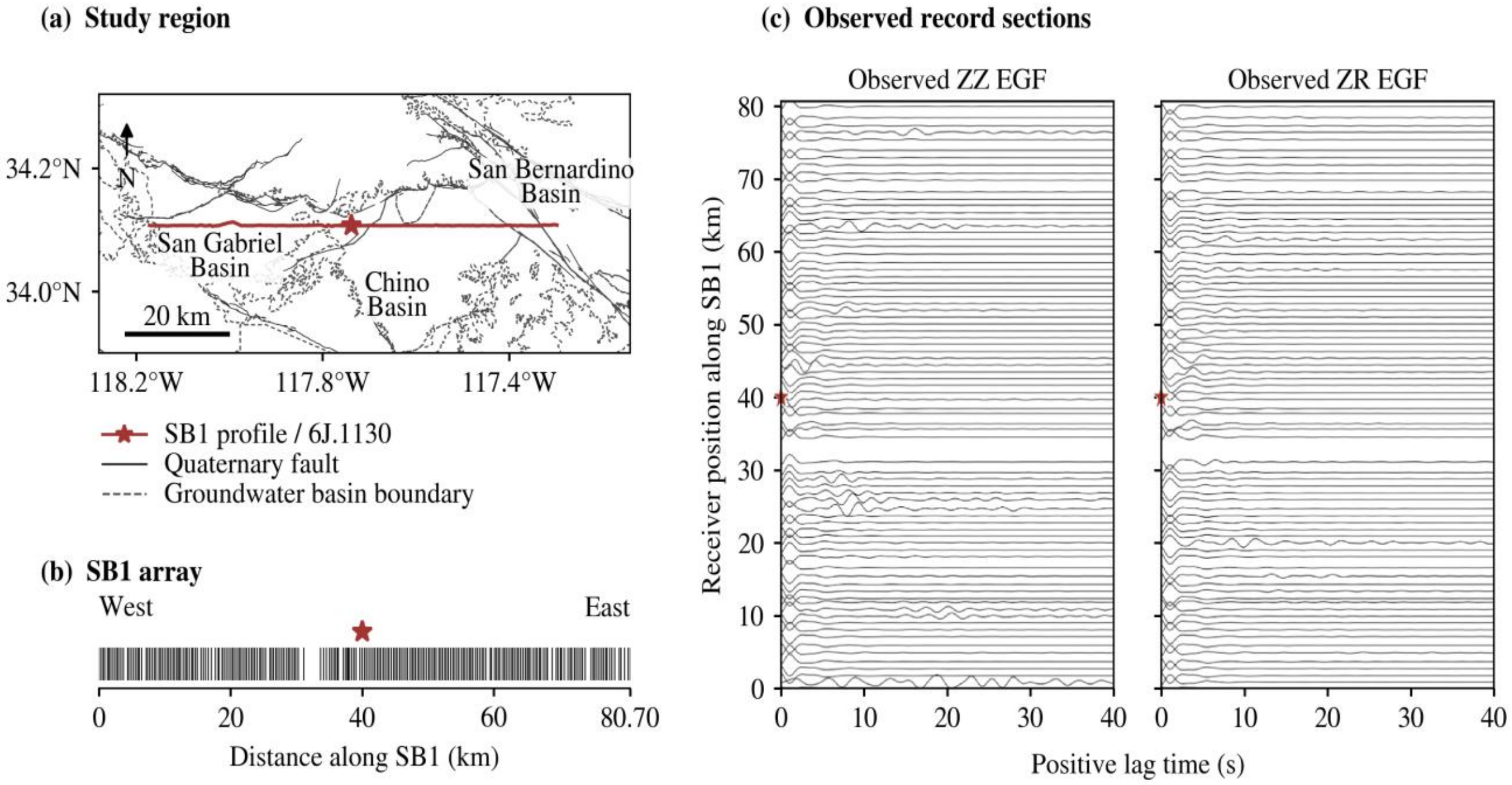

Figure 9. Study region, SB1 array geometry, and representative ambient noise observations in southern California. (a) Geographic location of the SB1 profile and its stations, based on the BASIN station archive (Persaud, 2019). Thin black lines indicate selected USGS Quaternary fault traces, and dashed outlines denote groundwater basin boundaries from the California Department of Water Resources Bulletin 118. (b) Distribution of the 234 receiver positions along the 80.7-km SB1 profile used in the processed data set of Zou et al. (2025). (c) Observed vertical–vertical (ZZ) and vertical–radial (ZR) empirical Green’s functions for a representative virtual source at station 6J.1130, approximately 40.01 km along the profile, as indicated by the red stars. The displayed records are demeaned, band-pass filtered at 0.2–0.5 Hz, phase corrected, and shown over a positive lag-time window of 0–40 s. Every third receiver is displayed, with each trace normalized individually for visualization.

For efficient elastic forward modeling under field acquisition conditions, we use the pretrained HNO and its associated normalization parameters provided by Zou et al. (2025). The HNO learns the mapping from medium properties to wavefields for the frequency-domain elastic wave equation and directly predicts frequency-domain wavefields for prescribed velocity models and source conditions, avoiding repeated conventional numerical wave-equation solutions during iterative inversion.

The computational domain extends 80.7 km horizontally along SB1 and 40 km in depth and is discretized on a $256 \times 128$ grid. The HNO takes P- and S-wave velocity models, a source representation, and frequency as inputs, predicts the corresponding complex wavefields, and samples them at the actual receiver locations. The HNO parameters remain fixed throughout inversion, while gradients of the target waveform misfit are propagated through the HNO to the velocity prediction network to update the velocity models.

To investigate the dependence of field-data inversion on the initial velocity structure, we use three initial models: a one-dimensional (1-D) velocity model, a smoothed version of the Li et al. (2023) model, and a smoothed version of CVM-S4.26 (Lee et al., 2014). The 1-D model is constructed from Li velocity information associated with the 1-D initialization of Zou et al. (2025). The three models contain different degrees of lateral velocity information, allowing the effects of auxiliary-model constraints to be evaluated under different initialization conditions. As in the synthetic experiments, we use a residual U-Net to predict velocity models but extend it to two input and two output channels for P- and S-wave velocities. Zero initialization of the final layer ensures that the network initially outputs the prescribed initial model.

In field applications, existing regional velocity models can provide background velocity and structural information for target inversion. To investigate how such information can be used to construct auxiliary models, we generate 200 pairs of auxiliary P- and S-wave velocity models for the principal experiments in this section. We use the 1-D S-wave background velocity profile derived from CVM-S4.26 in the original HNO data-generation workflow, introduce spatially correlated 2-D velocity perturbations, and construct corresponding P-wave velocity distributions. These models contain the regional depth-dependent background velocity trend and diverse lateral perturbations but do not prescribe the actual basin geometry of the target region.

Following the auxiliary-model selection concept in Section 2, we use the HNO to predict seismograms for the candidate models, rank the candidates by an offline waveform misfit metric, and retain the 30 models with the lowest misfit. Because offline screening uses a misfit metric evaluated before rescaling the HNO outputs and normalizing the complex spectra to unit amplitude, its criterion differs from the target waveform misfit used in online inversion. At each parameter update, eight auxiliary models are randomly sampled without replacement from the retained ensemble and assigned weights using a softmax function of their misfit values. Their weighted average provides a model-space consistency constraint on the current velocity model. Unlike the Marmousi experiments, this application does not include an explicit Helmholtz residual loss. The model-space consistency loss weight is set to 0.1 in the principal experiments.

The residual U-Net parameters are optimized using Adam for 50 epochs with an initial learning rate of 0.05. Frequency content is introduced in four cumulative stages, each retaining the lower frequencies used in the preceding stage. We also retain a weak P–S velocity coupling constraint based on the empirical relations of Brocher (2005), with a weight of $6 \times 10^{-7}$, to maintain a reasonable relationship between the two velocity parameters. For each of the three initial models, we perform inversions with and without auxiliary model-space consistency, yielding six principal inversion runs.

Because the true subsurface velocity structure is unknown in the field study region, we evaluate inversion results by examining both velocity structures and their fit to the target waveforms. We first compare the fit of different inverted models to the observed data through forward simulations of the saved velocity models using the same operator. We then compare the reconstructed S- and P-wave velocity structures for the three initial models with the inversion results of Zou et al. (2025) and the sediment–basement interface information of Villa et al. (2023), examining the correspondence between reconstructed structures and results from previous regional geophysical studies.

## 4.2 Waveform Fits and Recovered Velocity Structure

To quantify the fit of the inverted models to the target observations, we evaluate saved velocity models from the six principal inversions using the same pretrained HNO. The evaluation includes all 234 virtual sources and only records with source–receiver offsets greater than 5 km. Unlike the epoch-averaged waveform loss recorded during inversion as the model evolves, the mean squared waveform misfit reported here is calculated for fixed velocity models, allowing direct comparison of their fits to the target observations.

For the 1-D, Li, and CVM-S4.26 initial models, the mean squared waveform misfits over the full data set change from 0.8345, 0.7722, and 0.7612 without auxiliary consistency to 0.8223, 0.7795, and 0.7772 with auxiliary consistency, respectively. The misfit decreases for the 1-D initial model but increases slightly for the Li and CVM-S4.26 initial models. Overall, the inversions with and without auxiliary consistency yield comparable waveform fits.

To further examine how the inverted models reproduce the field observations, Figure 10 compares observed waveforms for four representative virtual sources with those predicted from different velocity models. We focus on inversions initialized with the smoothed Li model because their deep velocity structures differ considerably depending on whether auxiliary constraints are included. Receiver wavefields are computed using the same HNO for all velocity models. After restoring the HNO output scale, we apply the same unit-amplitude normalization to the predicted and observed complex spectra. The figure shows band-limited time-domain ZR waveforms at selected receiver locations; the corresponding waveform misfit includes the real and imaginary parts of the complex spectra for both ZZ and ZR components.

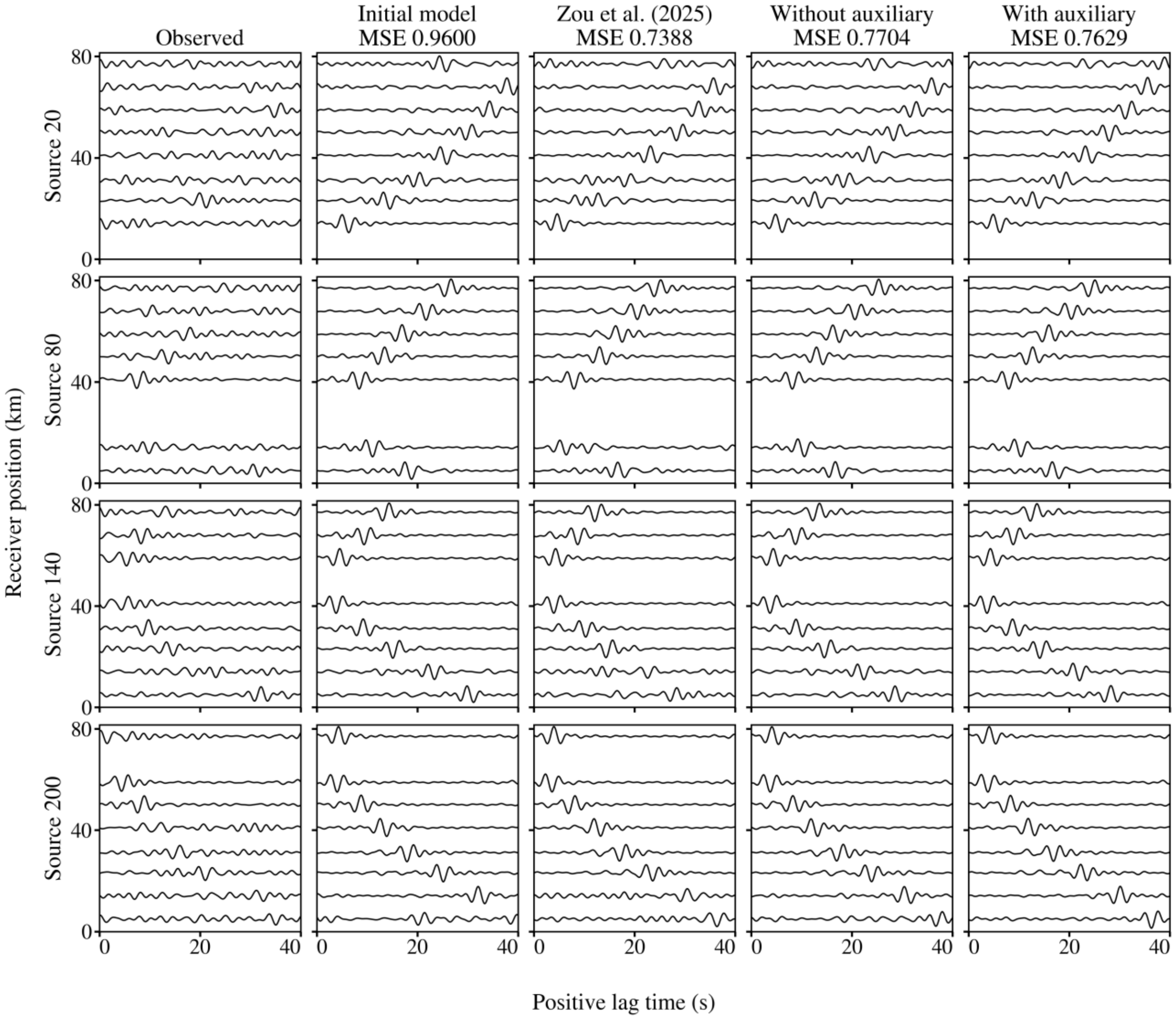

Figure 10. Observed and predicted waveforms for four representative SB1 virtual sources (zero-based indices 20, 80, 140, and 200). Columns show the observed records and predictions from the smoothed Li initial model, the corresponding published inversion of Zou et al. (2025), and the inversions without and with auxiliary consistency, respectively. Individual traces show band-limited ZR-component waveforms at selected receiver positions. Column annotations are pooled four-source frequency-domain MSE values, including the real and imaginary parts of both ZZ and ZR components at offsets greater than 5 km.

Compared with the predictions from the initial velocity model, the inverted models generally reproduce the principal variations in observed waveforms with receiver position more closely, although discrepancies persist at some receivers. For the four virtual sources shown in Figure 10, the waveform mean squared misfits are 0.9600 for the Li initial model, 0.7388 for the corresponding inversion of Zou et al. (2025), and 0.7704 and 0.7629 for our inversions without and with auxiliary constraints, respectively. Both of our inversion results improve waveform fitting substantially relative to the initial model.

Notably, auxiliary constraints slightly reduce the waveform misfit for this four-source subset, whereas the misfit evaluated over all 234 virtual sources increases for the Li initial model. The structural changes induced by auxiliary constraints therefore affect the fits to different records differently, and improved fitting for a local subset does not necessarily imply an improved fit to the full data set. Figure 10 primarily illustrates waveform fitting for representative observations; overall waveform fitting performance is evaluated using statistics from all valid records.

Figure 11 shows the S-wave velocity structures along SB1 obtained from the three initial models and compares them with the inversions of Zou et al. (2025) for the corresponding initialization conditions. The sediment–basement interface reported by Villa et al. (2023) is superimposed on each velocity model to examine the correspondence between reconstructed velocity structures and existing basin geometry information.

Starting from the smoothed Li model, the inversion with auxiliary consistency reproduces laterally varying shallow low-velocity structures, with generally thicker low-velocity layers in the western part of the profile and shallower structures toward the east. At approximately 17–20 km along the profile, the basin bottom reported by Villa et al. exhibits a pronounced depression, and the inversion shows low-velocity structures extending to greater depths in the corresponding region. The inversion of Zou et al. exhibits a similar large-scale basin geometry, although local velocity values and the velocity transition between sediments and basement differ among inversion models.

The inversions with and without auxiliary consistency exhibit appreciable differences in velocity structure at depth. For the Li initial model, inversion using only the target waveform misfit produces a pronounced, laterally undulating high-velocity zone at depths of approximately 5–8 km. Auxiliary consistency suppresses local velocity maxima in this zone and produces a more gradual vertical velocity transition beneath the basins while retaining the principal shallow low-velocity structures. Notably, the auxiliary models used in the principal inversions contain only regional background velocity information and 2-D perturbations, without prescribing the actual lateral basin geometry. They thus influence subsurface velocity distributions primarily by providing additional background velocity constraints rather than directly imposing a specific basin geometry on the inversion.

For the smoothed CVM-S4.26 initial model, inversions with and without auxiliary constraints retain the principal shallow low-velocity structures and deep velocity trends, and their differences are smaller than those for the Li initial model. For the 1-D initial model, inversion using the target waveform misfit alone retains a pronounced, approximately horizontal layered velocity structure at depth, whereas auxiliary consistency introduces more pronounced lateral velocity variations in some regions. However, local velocity anomalies persist near 15 km and 65–75 km along the profile that are not consistently reproduced for other initial models. Overall, broad basin-scale low-velocity structures exhibit common features across initialization conditions, whereas some deep and local anomalies remain dependent on the initial model.

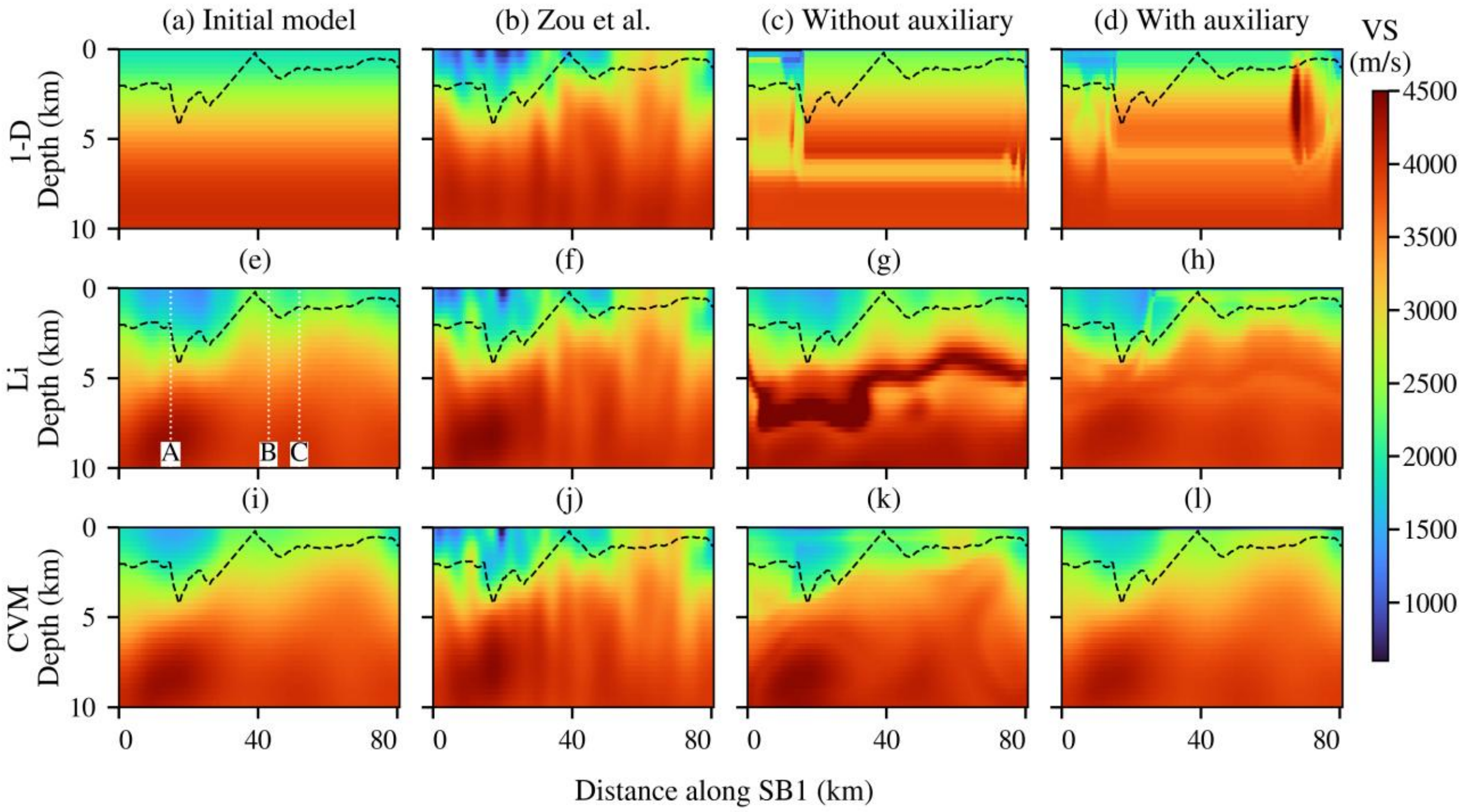

Figure 11. Reconstructed S-wave velocity structures along the SB1 profile for three initial models. Rows correspond to the one-dimensional, smoothed Li, and smoothed CVM-S4.26 initial models. Columns show the initial velocity models, the corresponding published inversions of Zou et al. (2025), and the residual U-Net inversions without and with auxiliary consistency, respectively. Black dashed curves

denote the sediment–basement interface reported by Villa et al. (2023). Vertical markers A–C in panel (e) identify the locations of the velocity profiles in Figure 12. All panels show the upper 10 km of the computational domain using a common velocity scale and vertical exaggeration.

To further examine the effects of auxiliary consistency on vertical velocity structure in different geological settings, we extract vertical S-wave velocity profiles from the inversions initialized with the Li model at three representative locations: within the San Gabriel Basin, in the transition between basins, and within the Chino Basin. These correspond to locations A, B, and C at 14.87, 43.04, and 51.90 km along SB1, respectively (Figure 11). Figure 12 compares the initial velocity model, the inversion of Zou et al., and our inversions with and without auxiliary consistency, together with the corresponding basement depths of 2.16, 1.01, and 1.10 km reported by Villa et al.

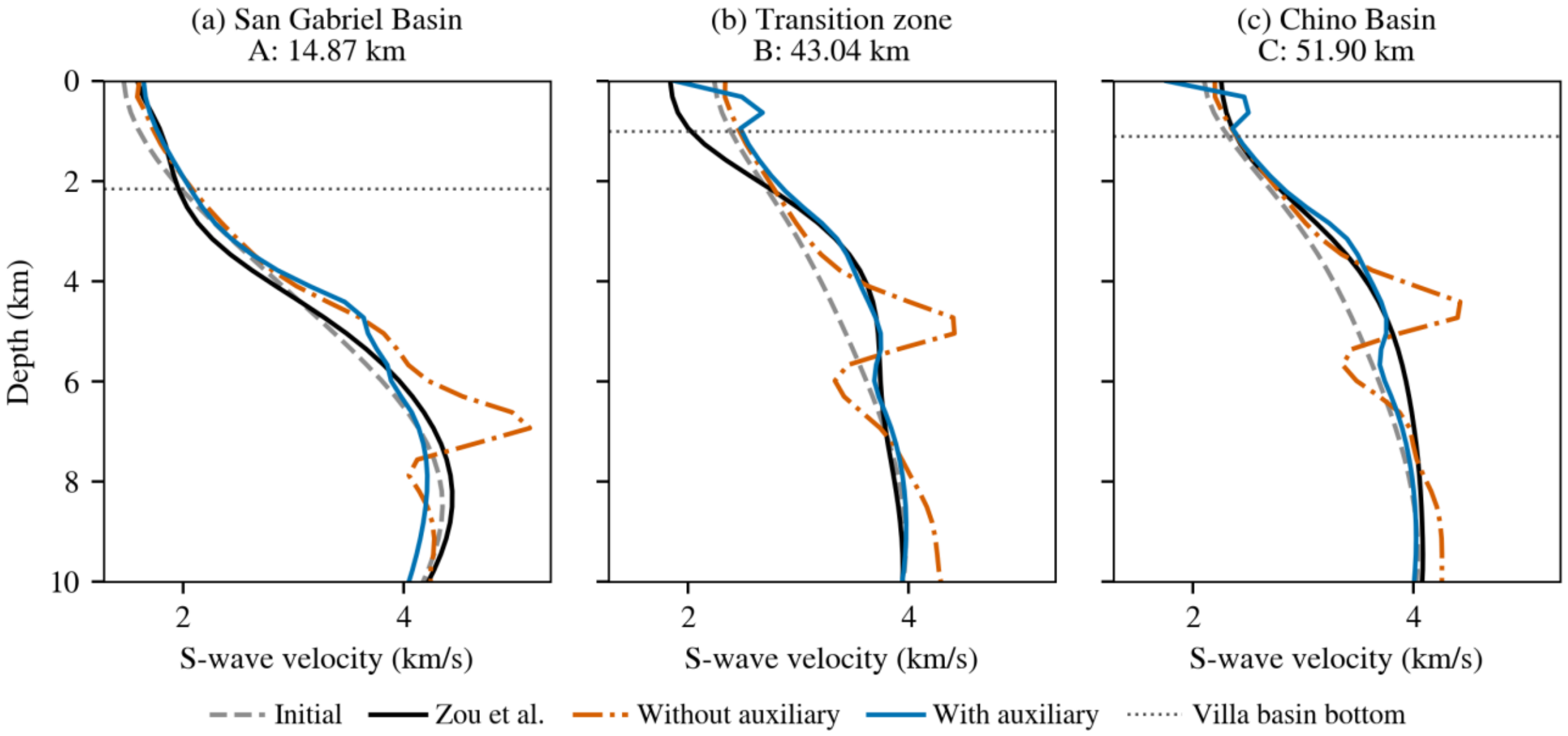

Figure 12. Vertical S-wave velocity profiles at three representative locations along SB1 for the smoothed Li initial model. Panels (a–c) correspond to locations A, B, and C in Figure 11, at distances of 14.87, 43.04, and 51.90 km along the profile, respectively. Curves compare the initial velocity model, the corresponding published inversion of Zou et al. (2025), and the residual U-Net inversions without and with auxiliary consistency. All profiles are extracted from the same grid columns without additional smoothing. Horizontal dotted lines indicate the basement depths reported by Villa et al. (2023).

At location A in the San Gabriel Basin, inversion without auxiliary constraints exhibits a pronounced local velocity maximum at approximately 5–8 km depth. With auxiliary consistency, the velocity maximum is reduced and the vertical velocity variation becomes more gradual. The mean S-wave velocity over this depth interval decreases from 4.351 to 3.996 km/s. In contrast, at locations B and C in the interbasin transition and Chino Basin, auxiliary consistency also modifies local velocity maxima and vertical gradients, but mean S-wave velocities over the same depth interval increase slightly from 3.766 and 3.780 km/s to 3.801 and 3.833 km/s, respectively.

These profiles demonstrate that auxiliary consistency does not uniformly reduce deep velocities along the profile; rather, its effects on the local velocity distribution vary spatially. In the San Gabriel Basin, its principal effect is suppression of a deep high-velocity peak, whereas elsewhere both local increases and decreases in velocity occur. The variations at the three locations illustrate the spatially dependent influence of auxiliary constraints on deep velocity structure.

Figure 13 presents the reconstructed P-wave velocity models for the same inversion configurations. As in the S-wave models, auxiliary consistency reduces the deep high-velocity zone in the Li-start inversion and modifies the velocity distribution near parts of the sediment–basement interface. For the 1-D initial model, auxiliary consistency also modifies the nearly horizontal velocity distribution at depth, although some local velocity anomalies persist. In contrast, P-wave velocity models obtained from the CVM-S4.26 initial model exhibit relatively small structural differences with and without auxiliary constraints. These results indicate corresponding structural effects of auxiliary constraints on the two velocity parameters. However, because Rayleigh-wave observations provide more direct constraints on S-wave velocity and the inversion includes P–S velocity coupling based on Brocher's empirical relations, the P-wave results are primarily used to examine structural correspondence between the jointly inverted parameters rather than to independently validate S-wave velocity structure.

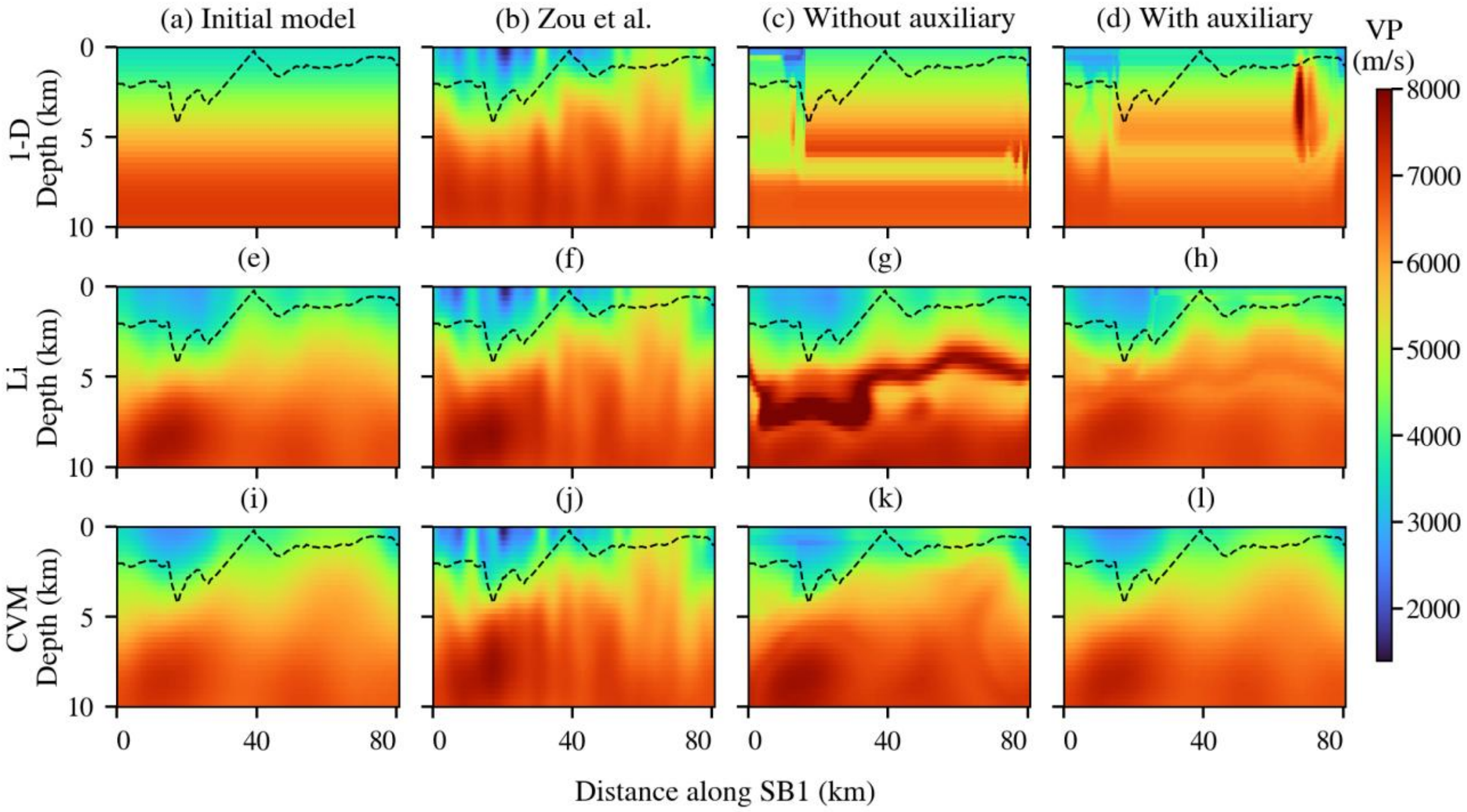

Figure 13. Reconstructed P-wave velocity structures along the SB1 profile. The initial models, inversion configurations, panel arrangement, and reference sediment–basement interface are identical to those in Figure 11. All panels share a common P-wave velocity scale, independent of the S-wave velocity scale used in Figure 11.

Taken together, these results indicate that auxiliary models constructed from regional background velocity information provide additional velocity constraints beyond the target observations in FWI of ambient noise data. Their influence is particularly apparent for the 1-D and Li initial models, including the reduction of some deep high-velocity anomalies and modifications to vertical and lateral velocity distributions, while the principal shallow basin low-velocity structures remain broadly consistent with existing regional inversion results. However, the specific effects depend on the initial model and spatial location, and greater structural agreement among inversion models does not necessarily imply an improved fit to the target waveforms.

# 5 Discussion

The synthetic experiments show that a suitable initial velocity model improves FWI convergence and reconstruction accuracy, but the target waveform misfit alone may still provide insufficient constraints on subsurface velocity structures when acquisition coverage is limited. Auxiliary consistency constraints offer a means of incorporating velocity information beyond the target observations. The ambient noise full waveform inversion results further indicate that regional background velocity information can influence velocity reconstruction even when the auxiliary models do not contain the specific basin geometry of the target region.

Another advantage of the proposed approach is its ability to incorporate findings from existing geophysical investigations. In well-studied regions, velocity models derived from different data sets and inversion methods often differ in spatial resolution, structural characteristics, and uncertainty and may provide complementary subsurface information. When an existing velocity model is used for initialization, its influence is primarily exerted through the starting point of iterative inversion. In contrast, our approach allows multiple existing velocity models and geological information to be combined into an auxiliary ensemble, enabling information from different sources to constrain the inversion throughout iteration without treating any individual existing model as the true subsurface velocity structure.

Building on this concept, we use the SB1 profile to explore whether regional velocity information from different sources can be integrated into auxiliary-model construction, how the range of velocity variations within an auxiliary ensemble affects the inversion, and how such information influences velocity structures in geologically relevant local regions.

To further investigate the ability of the proposed approach to exploit existing regional information, we compare three auxiliary ensembles derived from different sources. The first ensemble incorporates four sources of prior regional geophysical information: the inversion model obtained by Zou et al. (2025) using 1-D initialization, the smoothed Li velocity model, the smoothed CVM-S4.26 model, and velocity models constructed using the sediment–basement interface information of Villa et al. (2023). Each of the four information sources contributes five candidate models and receives equal class weight in the auxiliary constraint, with weights within each class determined by waveform misfit. The second ensemble consists of 20 perturbed 1-D velocity models whose depth profiles are extended horizontally, so no lateral basin geometry is prescribed. The third ensemble contains 20 generic models sampled from the procedural and BP-derived model library, allowing us to examine the effects of nonregional velocity information. For this ensemble, the velocity models are resampled to a $256 \times 128$ grid, S-wave velocities are constructed according to $Vs = Vp/1.75$, and both velocity parameters are bounded within prescribed ranges.

To compare the effects of the auxiliary ensembles under consistent computational conditions, we perform direct grid-based optimization for 20 epochs, with gradient smoothing applied to velocity updates. This setting differs from the 50-epoch principal inversions with residual U-Net parameterization. The comparisons among auxiliary ensembles below are therefore made primarily within the common grid-based optimization framework.

Figure 14a shows representative S-wave velocity models from the three auxiliary ensembles. The regional ensemble contains lateral structures and depth-dependent velocity information from existing regional studies, whereas the 1-D ensemble contains only the depth-dependent background velocity trend. The rescaled generic ensemble differs substantially from both in its velocity distribution and spatial structure. Figure 14b shows the S-wave velocity reconstructions for the three initial models under constraints from the different auxiliary ensembles.

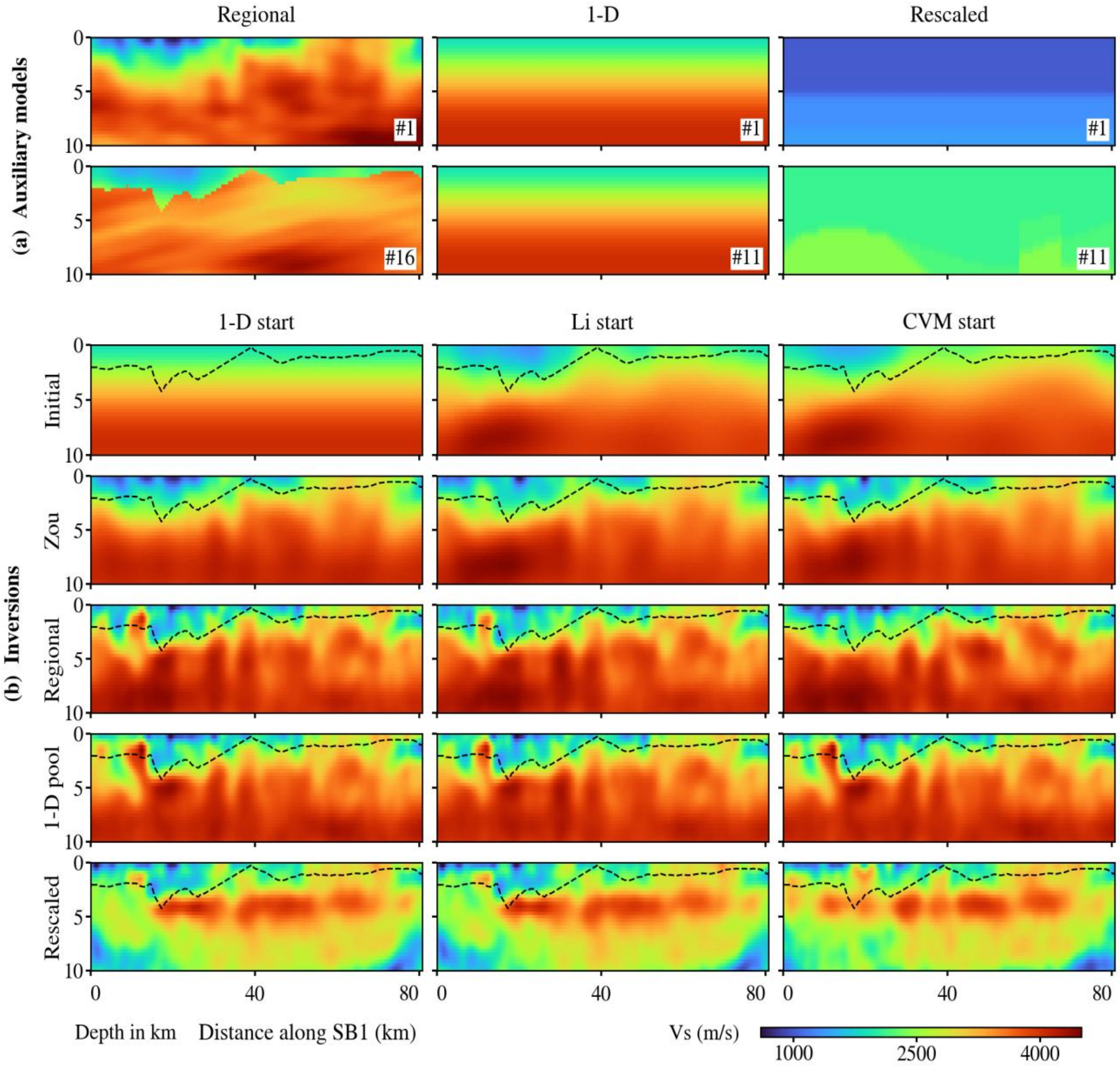

Figure 14. Auxiliary-model examples and grid-based ambient-noise waveform inversions along SB1. (a) Two representative S-wave velocity models from each of the regional, laterally uniform, and rescaled generic auxiliary ensembles. The numbers indicate the corresponding model indices within each ensemble. (b) S-wave velocity reconstructions obtained from the three initial models. Rows show the initial models, the corresponding published inversions of Zou et al. (2025), and the 20-epoch grid-based inversions using the three auxiliary ensembles. All panels share a common S-wave velocity scale. Black dashed curves in (b) denote the sediment–basement interface reported by Villa et al. (2023).

With the regional auxiliary ensemble, inversions from all three initial models generally retain broad basin-scale low-velocity structures along the profile, including low velocities extending to greater depths in the western basins, although local velocity discrepancies remain near the sediment–basement transition. Because the ensemble itself includes the inversion of Zou et al.

and the sediment–basement interface information of Villa et al., agreement between reconstructed structures and these previous results primarily reflects the influence of regional information on the inversion and does not constitute independent validation of reconstruction accuracy.

Although the 1-D auxiliary ensemble contains no prescribed lateral basin geometry, its inversions still develop basin-scale lateral velocity variations, with principal velocity structures resembling those obtained using the regional ensemble. This indicates that auxiliary models need not contain the complete geometry of the target region and can primarily provide information on depth-dependent background velocities, while the development of lateral structure remains jointly influenced by the target observations, initial model, and inversion process.

In contrast, the inversions using the rescaled generic ensemble differ considerably from those using the other two ensembles in deep velocity distributions and local lateral variations, exhibiting lower deep background velocities in some regions. These findings indicate that the background velocity values and their depth dependence within auxiliary models are important factors influencing the inversion results.

The comparisons show that auxiliary-model construction is not restricted to 2-D models containing complete subsurface structures. Where extensive regional investigations are available, velocity models and geological information from different sources can be combined. Where regional information is limited, suitable 1-D background velocity profiles can also provide complementary constraints. Auxiliary-model construction can therefore be adapted to the amount and type of geophysical information available for the target region.

Once the sources of auxiliary information have been determined, the range of velocity variations within the ensemble is another consideration. A narrower range preserves relatively consistent background velocity information, whereas a broader range encompasses more possible velocity structures. To investigate this effect, we construct two auxiliary ensembles with narrower and broader perturbations about the same 1-D background velocity profile. Each ensemble contains 20 models, and inversions are performed for all three initial models using the same 20-epoch direct grid-based optimization settings.

For the narrow-perturbation ensemble, additive random perturbations smoothed along depth are applied to the common background velocity profile. The standard deviation of the S-wave velocity perturbations before smoothing is 50 m/s, and the Gaussian smoothing scale is four depth grid points. The broad-perturbation ensemble uses multiplicative random fields and random perturbations to the velocity gradient to generate a wider range of velocities. Figure 15g shows the range of velocities at each depth for the two ensembles. Over the upper 10 km, the mean of the depthwise ensemble velocity ranges is 0.051 and 0.919 km/s for the narrow and broad ensembles, respectively.

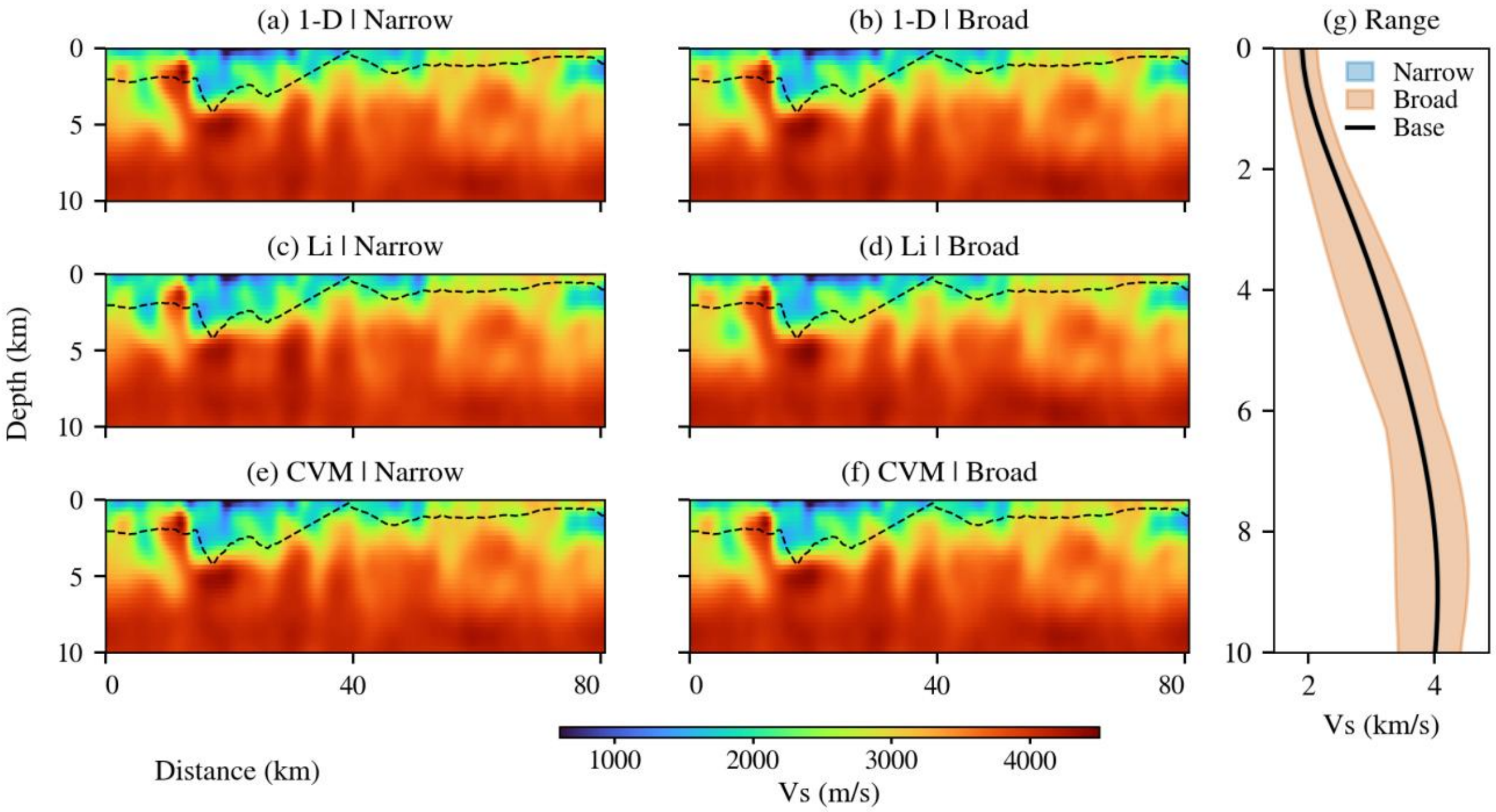

Figure 15. Effects of the velocity perturbation range of one-dimensional auxiliary ensembles on S-wave velocity reconstruction. Panels (a–f) show the 20-epoch grid-based inversion results for the one-dimensional, smoothed Li, and smoothed CVM-S4.26 initial models using the narrower and broader auxiliary ensembles. Panel (g) shows the depth-dependent velocity ranges of the two ensembles, defined by the minimum and maximum velocities across the 20 auxiliary profiles at each depth. The black curve denotes the common background velocity profile. Black dashed curves in (a–f) indicate the sediment–basement interface reported by Villa et al. (2023). All velocity sections display the upper 10 km of the computational domain.

Despite the substantial difference in velocity ranges between the two ensembles, inversions from all three initial models generally exhibit comparable large-scale velocity structures. The main differences are concentrated in local velocity distributions and the velocity transition near the sediment–basement interface.

For the 1-D, Li, and CVM-S4.26 initial models, the final-epoch mean waveform losses for the narrow and broad ensembles are 0.7137 and 0.7143, 0.7197 and 0.7147, and 0.7158 and 0.7148, respectively. The differences in waveform loss are small, and increasing the perturbation range does not consistently yield a lower loss. It should be noted that the two ensembles differ not only in perturbation range but also in the method used to generate perturbations, and each result is obtained from a single inversion run for its configuration. The present comparison is therefore insufficient to isolate the effect of perturbation magnitude on inversion results. Taken together, Figures 14 and 15 indicate that, among the auxiliary ensembles examined here, those with similar regional background velocity trends can yield comparable large-scale velocity structures despite substantial differences in their perturbation ranges.

Differences among auxiliary ensembles are reflected not only in the overall velocity structure but also in geologically relevant local regions. To investigate how different types of regional auxiliary information affect velocities at the sediment–basement interface, we extract P- and S-wave velocities from each inverted model along the interface reported by Villa et al. (2023) and compare them with the inversion obtained by Zou et al. (2025) from a 1-D initial model. In addition to the previously described 1-D background-based and regional ensembles, we consider an auxiliary ensemble derived from three reference models (the three-base ensemble): the 1-D background velocity, smoothed Li, and smoothed CVM-S4.26 models. We generate 80 candidates from each reference model, yielding a total of 240 candidate models. For each inverted model, P- and S-wave velocities are extracted by linear interpolation at the prescribed basement depth in each common horizontal grid column. The results are shown in Figure 16.

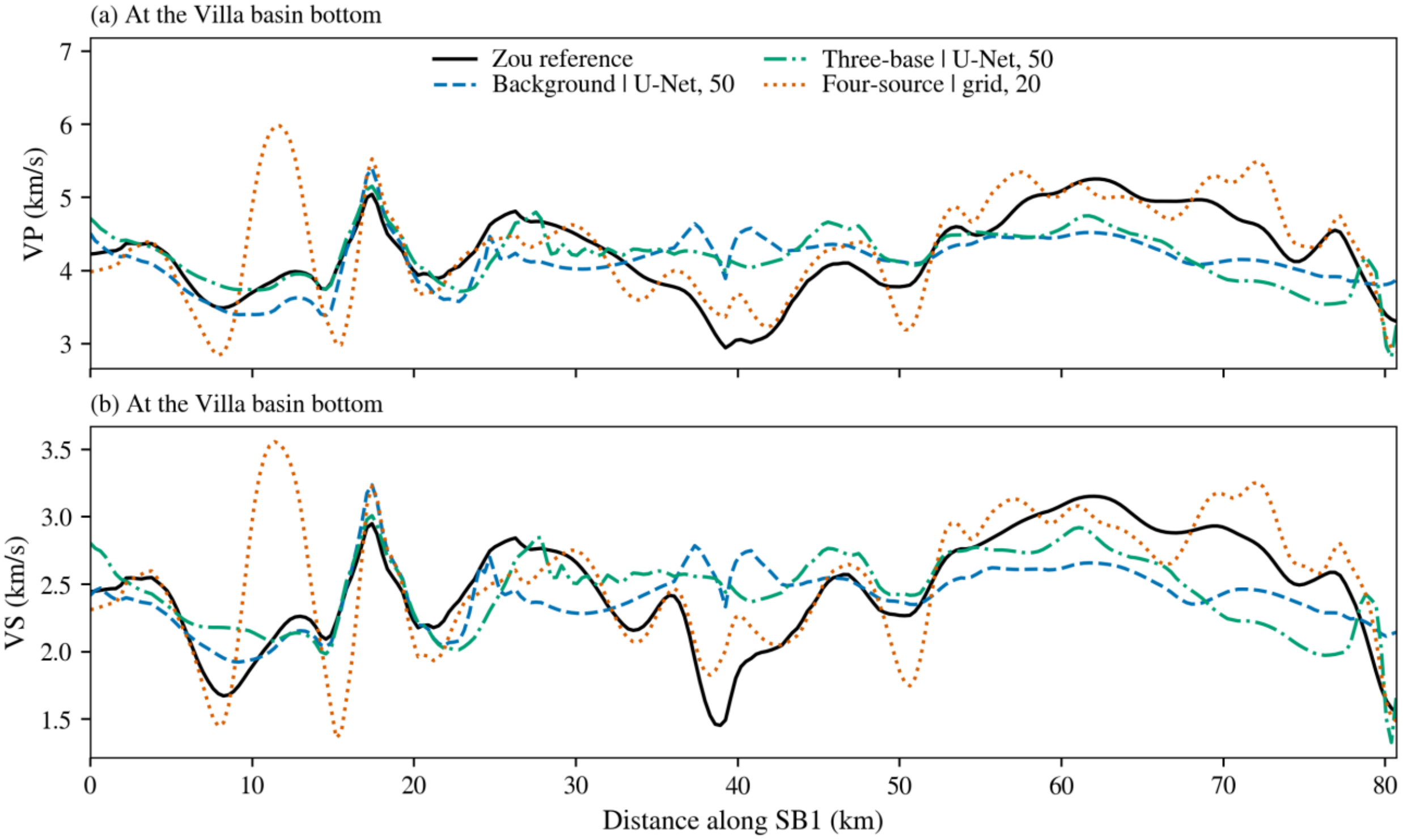

Figure 16. P- and S-wave velocities along the sediment–basement interface. Panels (a) and (b) show P-wave and S-wave velocities, respectively, extracted along the sediment–basement interface reported by Villa et al. (2023). Curves compare the published one-dimensional-start inversion of Zou et al. (2025) and the inversions obtained using the background, three-base, and regional auxiliary ensembles. Velocities are extracted at a common interface depth for each horizontal grid column using linear interpolation without additional smoothing. The legend distinguishes the 50-epoch residual U-Net and 20-epoch grid-based inversion settings. These curves characterize velocity variations along a prescribed interface rather than independently estimated basement depths.

The velocity curves obtained with different auxiliary ensembles exhibit similar trends along some portions of the profile but appreciable local differences elsewhere. At approximately 10–20 km along the profile, both P- and S-wave velocities for the regional ensemble exhibit relatively large local fluctuations, whereas the curves from the 1-D background and three-base ensembles are generally smoother. In the eastern portion of the profile, at approximately 55–75 km, the regional-ensemble velocity curves show broad trends similar to those of Zou et al.'s inversion, although local velocity values differ.

These results further illustrate differences in velocity distributions and lateral variations along the sediment–basement interface among models obtained with different regional auxiliary ensembles and inversion settings. The velocities in Figure 16 are sampled at common basement depths provided by an existing study and do not represent independent estimates of the sediment–basement interface. Moreover, some results use residual U-Net parameterization, whereas others use direct grid-based optimization. The comparison is therefore intended to characterize velocity structures associated with different auxiliary information and inversion settings rather than to establish a rigorous performance ranking of the inversion strategies.

These results illustrate the potential for integrating results from previous geophysical studies through auxiliary model ensembles. Velocity models and geological information obtained from previous investigations can serve as complementary constraints in new inversions rather than being used solely for initialization or comparison with inversion results. This approach combines velocity and structural information from different studies with the current seismic observations, providing additional constraints on subsurface velocity reconstruction.

Nevertheless, how to effectively integrate information from different sources remains an open question. Existing geophysical models differ in spatial resolution and uncertainty, and some may have been derived from identical or similar observational data. Increasing the number or diversity of auxiliary models does not necessarily introduce more independent information. In this study, auxiliary-model selection and weighting are primarily based on waveform misfit, and equal weights are assigned to different classes in the multisource regional ensemble. Differences in reliability, spatial resolution, and correlations among existing studies are not explicitly considered. Constructing auxiliary ensembles that account for these properties and determining the relative contributions of auxiliary information from different sources and at different spatial locations are important directions for further development.

The FWI of ambient noise data results are also subject to the nonuniqueness of the inverse problem. Different velocity models may explain the observed waveforms to a similar degree, and agreement with existing regional velocity models cannot directly establish inversion accuracy. In particular, when previous results are used both for constructing auxiliary models and for comparing inversion results, their influence on reconstruction must be distinguished from independent validation of velocity structure. In addition, some exploratory experiments in this section employ direct grid-based optimization to investigate different uses of auxiliary information. The performance of these ensembles within the shared-network parameterization framework remains to be investigated.

The effectiveness of warm-start initialization also depends on the training library of the inverse network and the acquisition conditions. Because the noise experiment uses a initial model and auxiliary ensemble obtained from noise-free observations, it primarily characterizes the robustness of the iterative inversion stage to noise in the seismic data. Although precomputing auxiliary wavefields avoids repeated solutions of the wave equation for auxiliary models during online inversion, auxiliary prediction and consistency-loss evaluation still incur additional computational costs. Future work should investigate generalization of the inverse network across geological structures and acquisition conditions, the full inversion workflow under noisy observations, and computational efficiency accounting for both offline preparation and online optimization, as well as extension of the framework to 3-D seismic inversion.

# 6 Conclusions

We develop a full waveform inversion approach combining neural network–based warm-start initialization with auxiliary consistency constraints. A pretrained inverse network predicts a initial velocity model from seismic observations, which is iteratively refined through neural network parameterization and differentiable forward modeling. Auxiliary models and their associated physical information provide additional constraints on reconstruction of the target velocity model. We assess the effectiveness of the proposed approach and its ability to exploit existing regional velocity information using synthetic Marmousi experiments and FWI of ambient noise data along the SB1 profile in southern California.

The Marmousi experiments show that, compared with Gaussian smoothing of the true velocity model, the initial model predicted by the inverse network contains more detailed subsurface structural information and yields smaller final velocity model errors across the source configurations examined. For the 13-source configuration, the velocity models obtained with learned and smoothed initialization have RMSEs of 291.1 and 322.3 m/s, respectively, and the warm-start inversion exhibits a more rapid reduction in model error. Under limited seismic data coverage, auxiliary consistency constraints further improve velocity reconstruction. For the single-source and four-source warm-start inversions, the constraints reduce final-iteration velocity RMSEs by approximately 13.3% and 7.8%, respectively. Moreover, given a common initial model and auxiliary ensemble, the iterative inversion stage continues to reduce the initial model error even for strongly contaminated seismic data.

FWI of ambient noise data indicates that regional background velocity information contained in auxiliary models can influence subsurface velocity reconstruction while maintaining comparable waveform fits. Incorporating auxiliary consistency reduces some deep high-velocity anomalies while retaining the principal shallow low-velocity basin structures. Further exploratory experiments show that regional velocity models, previous inversion results, and geological interface information from different sources can all be used to construct auxiliary models. Results from previous geophysical studies can thus contribute complementary information throughout a new inversion rather than serving only as initial models or references for comparison.

Overall, the proposed approach provides a means of improving FWI initialization and incorporating velocity information beyond the target observations, particularly for velocity reconstruction under limited seismic data coverage and the integration of findings from existing geophysical investigations.